\pdfoutput=1
\documentclass[letterpaper]{article}
\usepackage{aaai2027}
\copyrighttext{To appear in ICWSM 2027.}
\usepackage[hyphens]{url}
\usepackage{graphicx}
\usepackage{natbib}
\usepackage{caption}
\usepackage{booktabs}
\usepackage{tabularx}
\usepackage{amsmath}
\usepackage{amssymb}
\title{What Crosses Borders on Netflix? Origins, Markets, and Genre Signatures}
\author{
    Haewoon Kwak
}
\affiliations{
    Indiana University Bloomington\\
    hwkwak@iu.edu
}

\begin{document}

\maketitle

\begin{abstract}
Global streaming platforms now shape which countries' content becomes visible abroad. A long-standing debate asks whether such platforms broaden cross-border exposure or repackage existing hierarchies. Prior work has compared national markets in aggregate or fit gravity models to bilateral flows, leaving open which titles travel from where to where. We answer this at the title level. Using nearly $440{,}000$ weekly Netflix Top-10 entries from $94$ markets over $236$ weeks, we ask whether each title enters each foreign market's chart. These charts capture \textit{platform-mediated visibility}, the joint result of catalog availability, audience demand, and algorithmic exposure. We report three findings. First, stable country baselines carry most of the predictive signal. The producing country matters most, the watching market less, and title content adds a modest but robust increment. Surprisingly, country-pair proximity, such as distance and shared language, adds little beyond these baselines, and this pattern replicates on Steam's game charts. Second, a few origin-genre combinations travel beyond what origin and genre separately predict. They are Korean drama and Japanese action and family films. Third, markets with strong domestic production respond differently. Korea and Japan receive fewer than half of foreign global hits, and those reaching Korea arrive nearly three weeks after their global debut. The United States and India receive about $70\%$ of them within a week on average. Cross-border visibility on Netflix thus sits between the two views, structured by specific origin-genre signatures on top of a stable origin-and-consumer hierarchy.
\end{abstract}

\section{Introduction}
\label{sec:intro}
Does global media reduce cross-border cultural boundaries, or reorganize them? Content loses appeal when it crosses into foreign markets, a loss known as the \textit{cultural discount} \citep{hoskins1988reasons}. One classical view held that electronic media would shrink the distance between societies \citep{mcluhan1964understanding}. Applied to content that crosses borders, this view, which we call the \textit{barrier-reduction} account, expects mass distribution to weaken the cultural discount and broaden what audiences watch from abroad. The opposing view, the \textit{asymmetry-preservation} account, expected the same channels to preserve, or even deepen, existing hierarchies \citep{schiller1976communication}. The answer matters beyond cultural theory. It bears on how global platforms are governed and on how unequally the world's attention is distributed.

Global streaming platforms make this old question testable at scale. A single service now offers titles from dozens of national industries, streams them to audiences in nearly every country, and publishes charts of what each market watches. Early evidence from these traces runs in both directions. Five decades of pop-music charts show domestic bias increasing, not fading \citep{ferreira2013pop}. Spotify listening shows local preference rising \citep{way2020local}. In the other direction, Netflix makes films from many countries available in many others, with a far smaller US advantage than theatrical release gives \citep{aguiar2018netflix}, and its distribution network helps Korean content reach global audiences \citep{jin2023netflix}. Yet this evidence sits above the level of the individual title, and catalog availability alone does not show what audiences watch. Comparisons of consumption similarity capture how markets resemble one another in aggregate, but not which country produced the shared content \citep{platt2015international}. Aggregate origin-to-consumer models recover the direction, but collapse all titles into a single bilateral quantity \citep{disdier2010bilateral}.

In this work, we take the individual title as the unit of analysis. We use weekly Netflix Top-10 rankings from $94$ countries over $236$ weeks and ask whether each title becomes a Top-10 hit in each foreign market. We draw each title's origin and genres from public metadata. A hit in this data reflects \textit{platform-mediated visibility}, the joint result of catalog availability, audience demand, and algorithmic exposure. We do not separate these three processes. We instead ask where the variation in visibility lives: in the producing country's baseline (origin fixed effects, FE), in the watching market's baseline (consumer fixed effects), in what the title is (content), or in the relationship between the two countries (dyadic proximity, such as geographic distance and shared language). We structure the paper around three research questions:

\begin{itemize}
\item RQ1: Where does cross-border hit variation live: in origin, consumer market, title content, or country-pair proximity? (\S\ref{sec:hit_results})
\item RQ2: Which origin-genre combinations travel beyond what origin and genre separately predict? (\S\ref{sec:genre_country})
\item RQ3: How do markets with strong domestic production receive foreign content? (\S\ref{sec:asymmetries})
\end{itemize}

Our findings are as follows. For RQ1, stable country baselines carry most of the predictive signal. Origin matters most and the consumer market less. Title content adds a robust further increment, and the increment grows when the outcome is a hit that lasts for weeks. Country-pair proximity adds little once these baselines are in the model, our clearest negative result. The same hierarchy, and the same small proximity term, reappear on Steam's game charts (\S\ref{sec:steam_check}). For RQ2, three origin-genre combinations travel beyond what origin and genre separately predict. They are Korean Drama, strongest in TV form, and Japanese Action and Family on the film side. All three hold up under dyadic controls and the removal of their top titles, though none stays significantly above baseline in every yearly window. Japanese Thriller and Indian Thriller are conditional. The first rests on three titles, and the second disappears within films. For RQ3, strong domestic supply does not produce one reception pattern. We look at the four markets where domestic titles fill the largest share of the charts (US, KR, JP, IN).\footnote{Throughout the paper, we abbreviate countries by their ISO 3166-1 alpha-2 codes.} Korea and Japan receive foreign hits selectively. Fewer than half reach either market's chart, and in Korea they arrive nearly three weeks after their global debut. The United States and India receive about $70\%$ of them within a week on average. Table~\ref{tab:main_results} states each finding with its headline numbers.

\begin{table*}[t]
\centering
\small
\setlength{\tabcolsep}{4pt}
\begin{tabularx}{\textwidth}{@{}Xp{0.355\textwidth}l@{}}
\toprule
Finding & Headline numbers & \S \\
\midrule
Where a title comes from matters most; which market is watching matters less. &
AUC: origin $0.660$, consumer $0.550$, both $0.676$ &
\ref{sec:hit_hierarchy} \\
\addlinespace
Title content adds a modest lift, and a large one when a hit must last for weeks. &
$+0.07$ / $+0.14$ AUC &
\ref{sec:hit_content}, \ref{sec:sustained_hit} \\
\addlinespace
Country-pair proximity adds little once both countries' baselines are controlled. &
$+0.013$ AUC &
\ref{sec:hit_dyadic_sensitivity} \\
\addlinespace
Three origin-genre combinations travel beyond what the baselines predict: Korean Drama, strongest in TV form; film-side Japanese Action and Family. &
ORs $1.75$, $1.53$, $1.49$ &
\ref{sec:genre_origin}, \ref{sec:format_strat} \\
\addlinespace
The four domestic-strong markets do not receive foreign content alike. &
KR lag $+2.7$ wk; JP coverage $43\%$; US/IN $\approx\!70\%$ &
\ref{sec:reception_asymmetry} \\
\addlinespace
The hierarchy and the small proximity term replicate on Steam's game charts. &
Origin $0.618$, consumer $0.515$; dyadic $+0.013$ &
\ref{sec:steam_check} \\
\bottomrule
\end{tabularx}
\caption{Main results at a glance. All quantities are descriptive (\S\ref{sec:discussion}), and each section reports the robustness checks that bound its claim. AUC $=$ area under the ROC curve ($0.5 =$ chance); OR $=$ interaction odds ratio; hit coverage and lag are defined in \S\ref{sec:reception_general}.}
\label{tab:main_results}
\end{table*}

The findings sit between the two classical accounts. Global hits reach most markets, but reception has not converged. Visibility is structured by specific origin-genre combinations on top of a stable origin-and-consumer hierarchy. Methodologically, resolving flows at the title level reveals structure that aggregate comparisons miss, including how little country-pair proximity adds once both countries' baselines are controlled. Practically, the results show which content types have traveled beyond their origin's baseline, which genres carry each country's content abroad, and which markets take in fewer foreign hits.

\section{Related Work}
\label{sec:related}

\subsection{Cultural Trade and the Gravity Model}
The gravity model, originally developed for trade analysis \citep{tinbergen1962shaping}, has been widely applied to cultural goods. \citet{disdier2010bilateral} showed that bilateral trade in cultural products is strongly shaped by cultural proximity, and that cultural flows in turn predict broader economic exchange. \citet{ferreira2013pop} applied this framework to five decades of popular music charts in $22$ countries. They found that music trade is roughly proportional to countries' GDP and that the share of domestic music grew over recent decades. \citet{gomez2014what} examined digital track sales in $18$ countries from 2006 to 2011. Home bias declined, but the US share grew and the effect of distance strengthened. Falling trade costs therefore did not explain the shift. \citet{way2020local} analyzed Spotify listening across countries and found that preferences for local music rose between 2014 and 2019, with shared language and geographic proximity shaping listening more over time. \citet{duenas2023network} inferred a diffusion network of music videos and found that cultural, geographic, and historical factors drive it more than economic ones. We borrow the basic setup of this tradition: an origin, a consumer, and the proximity between them. We use it to ask what kinds of titles cross which kinds of borders.

\subsection{Cross-Cultural Content Consumption}
The tension between cultural homogenization and local resilience has been a central concern since Schiller's cultural imperialism thesis \citeyearpar{schiller1976communication}. Studies of streaming platforms have increasingly taken up this debate. \citet{lobato2019netflix} documented how Netflix's catalog varies widely across countries because of licensing, which makes it a globally branded but locally differentiated service. \citet{aguiar2018netflix} measured how widely each country's films reach Netflix catalogs abroad. US films are favored, but far less than in theatrical distribution. \citet{taneja2016global} showed that language and geographic similarity predict audience overlap between popular websites better than hyperlinks or genre do. \citet{jin2023netflix} examined how Netflix has reshaped Korean cultural production while carrying Korean content abroad. Because the platform sets the terms of that production, Jin reads the relationship as a form of platform imperialism. \citet{park2025social_language} compared Netflix, Spotify, and YouTube charts and found that Netflix content spreads mainly among linguistically similar countries, while music travels along social ties. \citet{bello2021cultural} found that Spotify charts across $39$ countries, and iTunes charts across $19$, grew more distinct from one another from 2017 on.

Another line of work compares countries by the content they share. \citet{platt2015international}, for example, linked countries by the YouTube videos that trend in both. Such comparisons show how similar markets are, but not which origin's titles reach which market. We model directional origin~$\to$~consumer ties for individual titles. This lets us tell apart the origin-side and consumer-side contributions to visibility, which similarity comparisons merge. We do not cluster origins or consumers into groups. Clustering addresses a different question, and we leave it to future work.

Both literatures model bilateral shares or aggregate tie strength, not whether individual titles become hits \citep{disdier2010bilateral,ferreira2013pop,duenas2023network}. With no title-level benchmark to compare against, we use held-out AUC (area under the ROC curve) to characterize how much each block of variables adds. Two of the three processes behind platform-mediated visibility are documented on Netflix. Licensing makes Netflix catalogs differ by country \citep{gomezuribe2016netflix,lobato2019netflix}. In 2015, recommendations influenced the choice of about $80\%$ of hours streamed on Netflix \citep{gomezuribe2016netflix}, and common recommenders can concentrate demand on already-popular items \citep{fleder2009blockbuster}.

\section{Dataset}
\label{sec:dataset}

\subsection{Data Collection}
We collected weekly Top-10 rankings from the official Netflix website \citep{netflix_top10}. The dataset spans $236$ weeks from July 4, 2021 to January 4, 2026. The main analyses focus on Netflix, and \S\ref{sec:steam_check} examines how far the structural findings travel beyond it.

\subsubsection{Scope and Coverage}
The data covers weekly rankings for both Films and TV shows across $94$ countries and territories (Netflix's reporting geographies, e.g., R\'{e}union). For the entire $236$-week period, $93$ of the $94$ countries have complete data. Russia has only $35$ weeks because Netflix suspended service there. We keep it in aggregate analyses and exclude it from analyses that need full temporal coverage. The final dataset has $439{,}660$ weekly ranking entries covering $10{,}749$ unique titles.

\subsubsection{Data Granularity}
In Netflix's charts, TV entries are listed by season. \textit{Stranger Things}, for example, appears as separate entries for Season 1, Season 2, and so on. We aggregate seasons to their parent show and treat each show name as one title, both in the title-level analyses and in the counts below. The $99$ names that appear as both a film and a series each count as one title.

Country-level data is rank-only, because Netflix reports viewing hours only globally. We therefore treat each country's weekly Top-10 as one unit of platform-mediated visibility, not as a measure of audience size. A \#1 in Liechtenstein weighs the same as a \#1 in India, because we study which content from which origins appears in which markets.

\subsection{Metadata Enrichment}
\label{sec:meta_enrichment}
The raw ranking data lacks content metadata. We matched Netflix titles to The Movie Database (TMDB) \citep{tmdb} for origin country, multi-label genre tags (see \S\ref{sec:anime_note} for TMDB's policy), original-language code, runtime, franchise membership, spoken languages, and other fields. \textit{Squid Game}, for instance, resolves to origin KR.

We exclude two kinds of TMDB fields. The first reflect the outcome itself. Revenue, popularity, vote average, and vote count accumulate after release. The second nearly duplicate origin and would be absorbed by the origin FE. A US-production-company indicator almost always marks a US title, and one-hot indicators for the top nine original languages almost always mark a language family. We also exclude production-scale fields (budget, cast and crew counts, production-company count, production-country count). Whether these fields are filled in at all is itself informative. A missingness audit (\S\ref{appendix:missingness}) shows that presence flags alone lift the FE-only AUC by $+0.026$, which supports the exclusions. The content variables used in \S\ref{sec:hit_results} are dummies for the twelve most common genres, runtime, a franchise indicator, spoken-language count, and administrative controls. The administrative controls are a Film/TV indicator from the Netflix charts, title age at first observation, and a missing-release-date flag.

The TMDB snapshot was collected on March 9, 2026, and all fields are treated as fixed at their collection dates. Automatic matching can attach a licensed title to a same-named production from another country, such as the Korean film \textit{Carter} credited to the US. We therefore audited the matched origins in two reviews, using language models as annotators and with the author adjudicating (\S\ref{appendix:origin_audit}). We resolve the origin of $95.2\%$ of unique titles ($10{,}231$ of $10{,}749$), and all numbers use the audited origins.

A co-production country listed in TMDB is kept only when a production company from that country is credited or the country's participation is documented, and \S\ref{appendix:coprod_sensitivity} compares results with TMDB's lists. Co-productions, $14.2\%$ of resolved titles, are handled by assigning one count to each listed origin. Origin-side totals therefore reflect how titles are institutionally credited. A single-origin-only sensitivity analysis in \S\ref{appendix:hit_sensitivities} preserves the qualitative patterns reported in this work.

\section{Cross-Border Hit Incidence: Origins, Markets, and Content}
\label{sec:hit_results}
Two descriptive patterns frame the analysis. First, cross-border visibility is concentrated in a few origins. The United States accounts for $49.6\%$ of Top-10 slots, the top three exporting origins (US, GB, KR) capture $65.1\%$, and the top five (adding ES and FR) capture $71.8\%$. This concentration is consistent with superstar economics \citep{rosen1981economics}. Second, most markets still draw content from many parts of the world. For each market, we count the UN M49-based origin subregions (e.g., Eastern Asia, Southern Europe) that each fill at least $5\%$ of its weekly Top-10 slots. Because $23$ of the $94$ markets lie in Latin America and the Caribbean, we split it into three intermediate regions (\S\ref{appendix:subregion_map}). The median market draws on $5$ of the $15$ subregions, and every market except Korea and the United States draws on at least $3$. Mexico, Venezuela, and four other Latin American markets ($7$ each) draw on the most. Korea ($2$), the United States ($2$), the United Kingdom ($3$), and parts of Northern Europe ($3$) draw on the fewest (Figure~\ref{fig:origin_subregion_diversity_map}).

The rest of this section asks how much of this structure the origin and consumer baselines, a title's content, and proximity between the two countries each carry at the title level.

\subsection{Model Specification}
\label{sec:model_spec}
For each unique title $t$ with origin $o$ and each consumer country $c$ (excluding domestic markets where $c = o$), we define a cross-border hit as follows:
\[
\text{Hit}_{t,o,c} =
\begin{cases}
1 & \text{if title } t \text{ appeared in country } c\text{'s Top-10} \\
0 & \text{otherwise}
\end{cases}
\]

For example, \textit{Squid Game} (origin KR) entered Brazil's weekly Top-10. The (\textit{Squid Game}, KR, BR) observation is a cross-border hit ($\text{Hit}_{t,o,c} = 1$). The binary outcome does not use rank positions within a Top-10 list. \S\ref{sec:sustained_hit} also analyzes a stricter \textit{sustained-hit} variant that requires Top-10 presence for at least $4$ weeks.

Our model starts from a two-sided fixed-effects (FE) baseline, with one intercept for each origin and one for each consumer market. It adds a title-level block of content variables (hereafter the \textit{content block}) and a block of country-pair proximity measures (hereafter the \textit{dyadic block}). The full specification is:
\begin{equation}
\begin{aligned}
P(\text{Hit}_{t,o,c} = 1) = \text{logit}^{-1}\big(& \beta_C^\top C_t + \beta_G G_{oc} + \beta_M M_{oc} \\
& + \beta_S S_{oc} + \beta_E E_{oc} + \beta_H H_{oc} \\
& + \alpha_o + \gamma_c\big)
\end{aligned}
\end{equation}
where $C_t$ is the content block (\S\ref{sec:hit_content}) and the remaining $oc$ terms form the dyadic block. $G_{oc}$ is log geographic distance from the CEPII gravity database \citep{cepii}. $M_{oc}$ collects common-language match from CEPII and, as a graded secondary measure, log lexicon similarity (LLS) from LexSim \citep{bella2021database,lexsim_database}. $S_{oc}$ is log social connectedness from Facebook's Social Connectedness Index (SCI) \citep{bailey2018sci,meta_sci}. $E_{oc}$ is log trade linkage from CEPII. $H_{oc}$ collects colonial-tie match from CEPII and majority-religion match \citep{owid_most_common_religion}. Hofstede cultural distance \citep{hofstede2010cultures} has been used to compare platform behavior across cultures \citep{garcia2013cultural}. We compute it as the Euclidean distance between two countries' scores on the six dimensions (2015 release). On our data it adds only $+0.003$ AUC (\S\ref{sec:hit_hierarchy}), and we leave it out of the equation. The dyadic sensitivity models in \S\ref{sec:hit_dyadic_sensitivity} still include it with log distance in their geography step. That test of residual proximity uses every proximity measure we have.

The origin FE $\alpha_o$ capture how often an origin's titles chart abroad on average, and the consumer FE $\gamma_c$ capture how often a market charts foreign titles on average. Each side's FE mix several unobserved factors. Origin FE absorb catalog representation, marketing investment, and audience appeal. Consumer FE absorb subscriber penetration, catalog depth, language localization, and market receptivity. The model therefore locates variation on the origin or the consumer side but does not identify the supply, curation, or demand mechanism behind it. \S\ref{appendix:access_robustness} examines the consumer side further. Broadband, pricing, and affordability explain about a quarter of the variance in consumer FE (\S\ref{appendix:access_fe_decomposition}). The ordering of models holds across access levels, while the origin-by-genre effects of \S\ref{sec:genre_country} vary across them.

\paragraph{Target of inference.}
A title appearing in country $c$'s Top-10 reflects three processes that public ranking data cannot separately identify: catalog availability (whether the title was licensed in $c$), audience demand (whether viewers chose it), and algorithmic exposure. In our data, a title never licensed in $c$ and a title available but not watched both contribute a zero to $\text{Hit}_{t,o,c}$. We therefore read the following results as patterns of platform-mediated visibility. A Netflix Originals-only subsample partly addresses availability (\S\ref{appendix:hit_sensitivities}), and a debut-window definition addresses unequal exposure windows (\S\ref{sec:eval_design}). Both preserve the model ordering.

\subsection{Primary Data and Evaluation Design}
\label{sec:eval_design}
Our main analysis panel, $D_{\text{main}}$, keeps the origins with at least $10$ resolved titles, so that each origin FE rests on enough titles. Each observation is a (title, origin, consumer market) triple. A co-produced title appears once for each credited origin (\S\ref{sec:meta_enrichment}), and domestic pairs ($c = o$) are excluded. $D_{\text{main}}$ has $N = 1{,}134{,}151$ observations across $10{,}205$ titles, $59$ of the $96$ origin countries, and $94$ consumer markets. Hits account for $15.3\%$ of them. The $37$ dropped origins contribute under $1\%$ of weekly Top-10 observations in the full Netflix panel, and \S\ref{appendix:threshold_sweep} reports which findings hold across other cutoffs. The models in Sections~\ref{sec:hit_results} and \ref{sec:genre_country} use $D_{\text{main}}$. The dyadic models fill missing SCI, Hofstede, and LLS values with the panel median (Table~\ref{tab:co_production_and_coverage}).

To compare models, we use cross-validation (CV) grouped by title and report held-out AUC. All rows of a title, including its rows for each co-producing origin, fall in the same held-out fold.

Three further designs check robustness. To test generalization over time, we split titles into $5$ contiguous cohorts by the week each title first appeared in any market, and evaluate models on cohorts held out of training. To account for dependence within country pairs, we collapse the panel to origin-consumer pairs and fit a grouped-binomial model. To give every title the same exposure window, we use a debut-window definition. It drops titles first observed in the first $12$ weeks, whose true debut may predate the panel, and counts a hit only when a title enters a market's Top-10 within $8$ weeks of its first appearance. The main analyses keep the permissive definition (\S\ref{appendix:hit_sensitivities}).

\subsection{The Origin-and-Consumer Hierarchy}
\label{sec:hit_hierarchy}
\begin{figure*}[t]
\centering
\includegraphics[width=\textwidth]{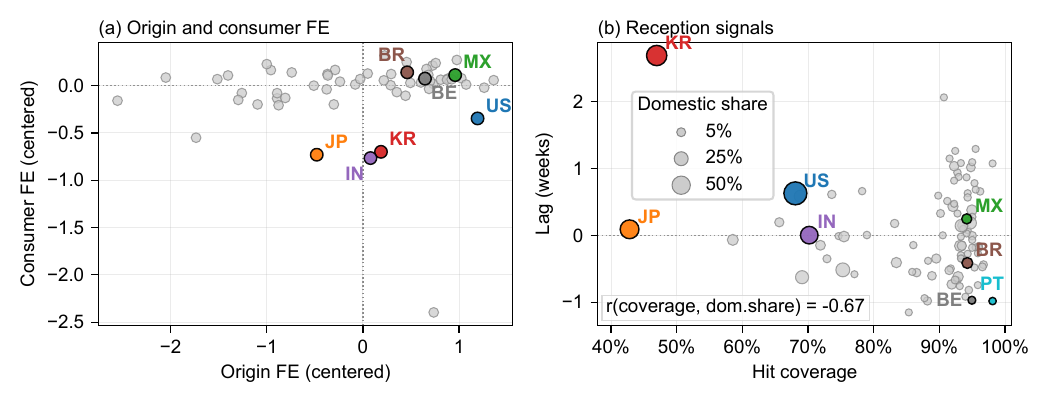}
\caption{(a) Each country placed by its centered origin FE ($x$) and consumer FE ($y$) from the FE-only model on $D_{\text{main}}$: positive $x$ marks origins whose titles chart abroad more often than the average origin, and positive $y$ marks markets that chart foreign titles more often than the average market. (b) Hit coverage vs.\ mean lag across the $93$ markets with complete weekly data (\S\ref{sec:asymmetries}); marker size $\propto$ domestic share. US, KR, JP, and IN have $\ge 40\%$ domestic share.}
\label{fig:main_two_panel}
\end{figure*}
\begin{table}[t]
\centering
\small
\setlength{\tabcolsep}{3pt}
\begin{tabular}{@{}lcrl@{}}
\toprule
Model & CV AUC & $\Delta$ & vs. \\ \midrule
Intercept only & $0.500 \pm 0.000$ & -- & \\
Origin FE only & $0.660 \pm 0.011$ & $+0.160$ & chance \\
Consumer FE only & $0.550 \pm 0.004$ & $+0.050$ & chance \\
\midrule
\multicolumn{4}{l}{\textit{Two-sided FE baseline ($D_{\text{main}}$, $59$ origins)}} \\
Origin $+$ consumer FE & $\mathbf{0.676 \pm 0.009}$ & $\mathbf{+0.176}$ & chance \\
\midrule
\multicolumn{4}{l}{\textit{Adding the title-level content block}} \\
FE $+$ content & $\mathbf{0.745 \pm 0.009}$ & $\mathbf{+0.069}$ & FE \\
\midrule
\multicolumn{4}{l}{\textit{Residual dyadic block (sensitivity, second run)}} \\
FE (this run) & $0.674 \pm 0.012$ & -- & \\
FE $+$ content (this run) & $0.744 \pm 0.010$ & -- & \\
FE $+$ geography & $0.684 \pm 0.012$ & $+0.010$ & FE \\
FE $+$ dyadic block & $0.691 \pm 0.012$ & $+0.017$ & FE \\
FE $+$ content $+$ dyadic & $0.758 \pm 0.010$ & $+0.013$ & FE$+$content \\
\bottomrule
\end{tabular}
\caption{Nested additive-logistic models; ``content'' $=$ the title-level content block. The dyadic block comes from a second grouped-by-title CV run on $D_{\text{main}}$ with hit-balanced folds, and its $\Delta$s are relative to that run's baselines (first two rows). $\Delta$s use unrounded AUCs.}
\label{tab:hit_prediction}
\end{table}

We find that a title's origin is the single strongest predictor of whether it crosses borders. For example, a US-origin title reaches a given foreign market's Top-10 in roughly $23\%$ of title-market pairs and a Japanese-origin title in only $5\%$ (\S\ref{sec:genre_general}). The origin FE absorb this kind of gap. Under grouped-by-title CV (Table~\ref{tab:hit_prediction}), origin FE alone reach AUC $0.660$ against a chance level of $0.500$, consumer FE alone reach $0.550$, and combining both sides yields $0.676$. The origin side carries roughly three times the consumer side's lift over chance. The ratio is indicative only, because AUC lifts are not a variance decomposition. \S\ref{sec:asymmetries} returns to what the smaller consumer lift means.

Figure~\ref{fig:main_two_panel}(a) shows this hierarchy. Each country is placed by its centered origin and consumer FE. A few origins (Norway, Spain, the US, Iceland, and the UK) sit far to the right, and most other origins cluster well to their left with similar origin FE. This top-heavy spread is what the origin FE absorb, and it gives the AUC of $0.660$ from origin FE alone. Figure~\ref{fig:main_two_panel}(b) shows the consumer-side patterns discussed in \S\ref{sec:asymmetries}.

Two checks bound this result. First, the baseline is stable across origin-inclusion thresholds (AUC $0.670$--$0.675$ from the top-$30\%$ cutoff to all $96$ origins) and after dropping the top three exporters (US, GB, KR; \S\ref{appendix:top_origin_removal}). The hierarchy does not rest on the three largest exporters. Second, absolute AUCs of $0.66$--$0.76$ mean modest discrimination for single observations, but each richer model beats the simpler one in every held-out fold (cross-fold standard deviations $\le 0.012$). The ordering of models is reliable even at these levels.

In gravity models of trade, economic mass and distance explain much of the flow between two countries. Here they add little once the two-sided baseline is in the model. GDP, taken from CEPII, is fixed per country in our data. The origin and consumer FE thus already absorb economic mass, and adding GDP and log distance in effect tests distance alone. It moves AUC by only $+0.007$. Hofstede cultural distance adds $+0.003$. This is our first negative finding. Distance carries little residual signal for title-level cross-border hits once each side's baseline is controlled. \S\ref{sec:hit_dyadic_sensitivity} extends this test to the full dyadic block, and \S\ref{sec:discussion} discusses what it means for the gravity tradition.

\subsection{Adding the Title-Level Content Block}
\label{sec:hit_content}
To ask how much a title's own characteristics add, we put the content block (\S\ref{sec:meta_enrichment}) on top of the two-sided FE baseline. Grouped-by-title AUC rises from $0.676$ to $0.745$ ($\Delta = +0.069$). In this additive model, most of the gain comes from the genre dummies and the administrative controls (format, title age, and a missing-release-date flag). Runtime, franchise membership, and spoken-language count add only $+0.003$ AUC further. We leave finer features (e.g., plot-summary embeddings) for future work.

CV grouped by franchise or collection (hereafter \textit{franchise-grouped CV}) holds out related titles together, such as movie franchises, sequels, and related series. It changes the overall AUC by at most $0.002$. The content block does not gain from leakage across related titles. Calibration plots (\S\ref{appendix:cv_calibration}) show predicted rates close to observed ones, with mild over-prediction in the top decile of the dyadic models.

\subsection{Content Controls and the Origin Hierarchy}
\label{sec:fe_mediation}
The content block also changes how the origin hierarchy reads. Part of what the origin FE absorb is each origin's content mix, that is, the genres and formats it produces. When we add the content block to the origin FE, the rank order of origin coefficients barely changes (Spearman $\rho = 0.98$). The coefficients of Japan, China, Korea, and India move down by $0.2$ to $0.3$, and those of the United States, Germany, and France move up by about $0.2$. Japan's coefficient becomes \textit{more} negative. Its genre mix usually travels well, yet its titles chart abroad less often than that mix predicts. The Chinese and Korean coefficients drop from above average to about average. Korea's small advantage in the FE-only model came from its content mix. \S\ref{sec:genre_country} decomposes these shifts by genre for Japan, India, and Korea. \S\ref{appendix:fe_attenuation_table} reports the per-origin shifts and \S\ref{appendix:threshold_sweep} their threshold sensitivity.

\subsection{Dyadic Proximity Block: Small Marginal Lift}
\label{sec:hit_dyadic_sensitivity}
Mass and distance are only part of what gravity-style models use. To test the remaining proximity measures, we add the full dyadic block. It contains geographic and Hofstede distance, common-language match and LLS, social connectedness, trade linkage, colonial tie, and majority-religion match. The block adds only $+0.013$ AUC over FE plus content, bringing the additive model to $0.758$. This is about a fifth of the content block's gain. Under franchise-grouped CV ($5$ seeds $\times$ $5$ folds), the lift is $+0.0135$ ($95\%$ CI $[+0.0130, +0.0139]$). The ordering FE $\rightarrow$ FE$+$content $\rightarrow$ FE$+$content$+$dyadic holds, but its last step is small. Proximity between two countries predicts little on Netflix that the two countries' own baselines do not already carry. Together with \S\ref{sec:hit_hierarchy}, this completes our negative finding for gravity-style terms.

Two cautions apply. First, the claim concerns held-out discrimination for single titles. In the dyad-collapsed grouped-binomial generalized linear model (GLM; Table~\ref{tab:collapsed_full_coefficients}), the dyadic coefficients have the expected signs and conventional significance. Proximity is associated with hits but adds little predictive lift. Second, the small lift does not mean that borders carry no friction. In our data the friction sits in the consumer-side differences that \S\ref{sec:asymmetries} examines. The same ordering holds on Steam's game charts, with a geography step of similar size (\S\ref{sec:steam_check}).

\subsection{Hits That Last}
\label{sec:sustained_hit}
The binary definition treats a title that charts for one week the same as one that stays for months. To see whether the two blocks play different roles for lasting hits, we redefine a hit as Top-10 presence for at least $K$ weeks. We call these \textit{sustained hits}. The median (title, market) pair stays on the list for $2$ weeks, and the 95th percentile for $7$. The $\ge 4$-week definition keeps about a fifth of the pairs that ever reach a Top-10, and the hit rate drops from $15.3\%$ to $\approx 2.7\%$.

We refit the FE-only and FE$+$content models on $D_{\text{main}}$ under the $\ge 4$-week definition. The content block's gain over FE grows from $+0.069$ for any Top-10 entry (Table~\ref{tab:hit_prediction}) to $+0.144$ for sustained hits (from unrounded AUCs), about $2.1$ times larger, and the FE$+$content AUC reaches $0.831$. A rarer outcome can be easier to discriminate, but the FE-only AUC barely moves across definitions ($0.676 \to 0.688$). The added lift therefore comes from content, not from the lower base rate. The ratio holds across origin cutoffs ($2.15$ at the top-$30\%$ set, $2.10$ at all $96$ origins; \S\ref{appendix:carveout_sweep}), and \S\ref{appendix:sustained_hit} adds the dyadic block. Together, the two definitions separate the roles of the two blocks. The FE baseline captures which titles reach a foreign Top-10 at all, and the content block, including format and title age, predicts which titles stay there.

\section{Origin-Side Export: What Travels Where}
\label{sec:genre_country}
Section~\ref{sec:hit_results} showed that the content block adds a clear gain over the two baselines. This section asks which parts of content carry that gain for which origins, starting with genre. We first describe hit rates across (origin, genre) combinations, then test origin-by-genre interactions for Korea, Japan, and India, and close with a case study of Japanese animation.

\subsection{Origin $\times$ Genre Hit-Rate Patterns}
\label{sec:genre_general}
To see where cross-border hits concentrate, we first compute per-observation Top-10 hit rates across (origin, genre) combinations in $D_{\text{main}}$. Three patterns stand out. First, hit rates vary sharply across origins. US-origin titles reach a Top-10 in roughly $23\%$ of observations and Japanese-origin titles in only $5\%$. The origin FE capture most of these differences. Second, within an origin, a few genres carry most of its cross-border presence. US rates are nearly flat ($20\%$--$25\%$ across six major genres), but across the same six genres, Japanese rates range from $2\%$ (Romance) to $11\%$ (Action) and Korean rates from $5\%$ (Romance) to $13\%$ (Drama). Third, the genres with the highest rates match familiar descriptions of national production. Korea peaks in Drama and Japan in Action, while the United States and India are comparatively flat across genres. \S\ref{sec:format_strat} returns to the Film/TV split behind these peaks.

These rates do not yet show overperformance. A high rate for Korean Drama could simply combine Korea's baseline with Drama's baseline. We therefore ask whether these concentrations exceed what additive origin and genre effects already predict. We focus on Korea, Japan, and India, whose FE coefficients shift visibly when content is added (\S\ref{sec:fe_mediation}). Korea and Japan also show genre concentration in hit rates, and India shows the FE shift despite flat rates across genres. China's coefficient also shifts, and we leave it to future work. The United States shows no genre concentration and is not included.

\subsection{Origin $\times$ Genre Decomposition for KR, JP, and IN}
\label{sec:genre_origin}
Within these three origins, we refit the FE-plus-content model with origin-by-genre interaction terms for the $12$ top-prevalence genres. Testing $3 \times 12 = 36$ interactions at once would produce some significant results by chance. We therefore apply the Benjamini--Hochberg false discovery rate (BH-FDR) correction at $q = 0.05$ across the $36$ combinations, which caps the expected share of false discoveries at $5\%$. This correction covers only the $36$ tests we ran. It does not account for our choice of Korea, Japan, and India after seeing the FE shifts in \S\ref{sec:fe_mediation}. A blind search over all $59 \times 12 = 708$ combinations would require correction across that larger set. \S\ref{appendix:carveout_fdr} reports the BH-FDR results and the version with dyadic controls.

Of the $36$ combinations, $33$ survive BH-FDR at $q = 0.05$. Ten are positive, with an interaction odds ratio (OR) above $1$. We focus on the five that rest on at least $40$ titles: KR $\times$ Drama, JP $\times$ Action, JP $\times$ Thriller, JP $\times$ Family, and IN $\times$ Thriller. We call them \textit{signatures}. The other five, JP $\times$ Documentary, KR $\times$ Animation, JP $\times$ Horror, KR $\times$ Adventure, and IN $\times$ Horror, rest on $5$ to $32$ titles each (\S\ref{appendix:carveout_fdr}). Signatures describe conditional associations in observed rankings, not causal effects of origin or genre on adoption. They survive BH-FDR with adjusted $p < 10^{-9}$, except IN $\times$ Thriller, whose adjusted $p$ is about $0.001$. The remaining $23$ significant combinations are negative. They show the genres that an origin exports less well than its baseline predicts. KR, for example, is negative in Romance, Family, and Mystery.

For Korea, the lift concentrates in a single genre, Drama (interaction OR $1.75$, $95\%$ CI $[1.63, 1.87]$). Holding the origin and genre main effects fixed, a Korean Drama has about three-quarters higher odds of a cross-border hit. Representative Korean titles with no other listed origin (\textit{pure-origin} titles) include \textit{Squid Game}, \textit{All of Us Are Dead}, and \textit{Alchemy of Souls}. \S\ref{appendix:representative_titles} lists titles for each signature. Drama accounts for $59\%$ of Korean rows in $D_{\text{main}}$. The lift sits in the largest part of Korean output. Most other top-twelve genres are significantly negative for KR (Romance OR $0.44$, Family $0.25$, Mystery $0.75$), and the positive Animation and Adventure terms rest on $24$ and $32$ titles. The Korean signature on Netflix is specific to Drama. This fits the finding in \S\ref{sec:fe_mediation} that Korea's small origin-level advantage comes from its content mix.

For Japan, the lift spans three genres, Action (OR $1.53$, $[1.41, 1.67]$), Thriller (OR $1.62$, $[1.40, 1.88]$), and Family (OR $1.49$, $[1.34, 1.67]$). The Horror lift noted above partly overlaps them. Apart from the Documentary term, whose lift comes from one of its five titles (\S\ref{appendix:carveout_fdr}), the other genres are null or negative, and Animation shows no lift (OR $0.93$, $[0.86, 1.01]$). Co-productions carry about half of the Japanese Action hits and three quarters of the Japanese Family hits. These two signatures therefore partly describe Japanese franchises produced with Hollywood partners. For India, Thriller shows a smaller lift (OR $1.15$, $[1.06, 1.25]$). Horror also shows a lift ($1.21$, $[1.03, 1.43]$), Drama falls below baseline ($0.89$, $[0.83, 0.96]$), and the other top-twelve genres are null or significantly negative. The Indian signature is Thriller-led in the main panel.

To check how robust the signatures are, we test them four ways: dyadic controls, the origin-inclusion sweep, yearly sub-windows, and a leave-top-title refit that removes each combination's three biggest pure-origin titles. KR $\times$ Drama, JP $\times$ Action, and JP $\times$ Family survive dyadic controls, every cutoff of the sweep, and the leave-top-title refit. Their ORs are $1.77$, $1.54$, and $1.50$ with dyadic controls (\S\ref{appendix:carveout_fdr}) and $1.71$, $1.24$, and $1.39$ without their top titles (\S\ref{appendix:leave_top_title}). JP $\times$ Action loses about half of its lift on the log-odds scale in the refit. The two Thriller signatures are conditional. JP $\times$ Thriller survives dyadic controls ($1.63$) and the sweep but rests on three titles. Removing \textit{Bullet Train Explosion}, \textit{Demon City}, and \textit{Re/Member} takes it below baseline ($0.72$). IN $\times$ Thriller survives dyadic controls ($1.15$) and the sweep but not the leave-top-title refit ($1.07$, $[0.98, 1.16]$) or the film stratum (\S\ref{sec:format_strat}).

The signatures also move over time. Across four $12$-month windows (\S\ref{appendix:signature_evolution}), KR $\times$ Drama is above baseline in three and below it in 2022--23. JP $\times$ Family and JP $\times$ Thriller are also above it in three and null in the other (2024--25 and 2021--22, respectively). JP $\times$ Action is above it in the middle two windows. IN $\times$ Thriller is above it in two and below it in 2021--22.

Several mechanisms fit the same positive ORs: format clustering in Korean drama, production clusters in Japanese action, overseas demand for Bollywood-style thrillers, or production-system regularities that broad genre dummies do not isolate. We do not adjudicate among them. In cultural-discount terms, the signatures mark the genres in which these origins' titles face a smaller discount than their origin baseline predicts (\S\ref{sec:discussion}).

A complementary consumer-by-genre analysis covers eight markets, the four with the largest domestic shares (KR, JP, US, IN) and four high-volume markets (MX, BR, PT, BE). Unlike the export side, it finds many moderate import-side preferences but no dominant combination (\S\ref{appendix:consumer_genre}).

\subsection{Format Stratification: What Carries Each Signature}
\label{sec:format_strat}
To locate which format carries each signature, we refit the main-panel interaction specification separately within Film and TV titles, using Netflix's chart category. TMDB uses separate genre vocabularies for films and TV. The TV vocabulary has no Action, Thriller, Romance, Adventure, or Horror tags and uses combined labels such as ``Action \& Adventure'' instead. Combinations built on those five tags contain only films. JP $\times$ Action, JP $\times$ Thriller, and IN $\times$ Thriller have no TV titles in $D_{\text{main}}$.

Table~\ref{tab:film_tv_stratified} reports the results. KR $\times$ Drama is strongest in TV serials (OR $1.46$) but also holds among films ($1.16$). Both stratum ORs are smaller than the pooled $1.75$ but stay above $1$. Korean films add a Thriller lift of $1.56$, carried by action thrillers such as \textit{Carter}, while Action is null ($0.94$). The Japanese signatures sit on the film side. JP $\times$ Action strengthens to $2.55$ among films. JP $\times$ Family reaches $3.40$ among films and falls below baseline in its small TV stratum ($0.50$, $8$ titles). IN $\times$ Thriller does not survive the stratification. Within films it is $0.93$ ($[0.85, 1.01]$). Indian Thrillers are all films, and the pooled model has a common Film/TV control but none specific to India. The pooled IN $\times$ Thriller term can therefore pick up an India-specific difference between films and TV, and little remains for the genre once formats are separated. Japanese Animation also splits by format, below baseline among films ($0.34$) and above it among TV series ($2.02$). \S\ref{sec:anime_note} examines this case. The signatures are best read at the format level. Korean Drama travels most as TV series, and the Japanese signatures are film phenomena.

\begin{table}[t]
\centering
\small
\setlength{\tabcolsep}{3pt}
\begin{tabular}{lrrrr}
\toprule
 & \multicolumn{2}{c}{Film} & \multicolumn{2}{c}{TV} \\
Combination & OR $[95\%$ CI$]$ & $n$ & OR $[95\%$ CI$]$ & $n$ \\
\midrule
KR $\times$ Drama     & $1.16\,[1.03, 1.31]$ & $174$ & $1.46\,[1.32, 1.62]$ & $284$ \\
JP $\times$ Action    & $2.55\,[2.27, 2.87]$ & $140$ & --                  & $0$   \\
JP $\times$ Thriller  & $1.88\,[1.59, 2.22]$ & $53$  & --                  & $0$   \\
JP $\times$ Family    & $3.40\,[2.93, 3.94]$ & $40$  & $0.50\,[0.33, 0.76]$ & $8$   \\
IN $\times$ Thriller  & $0.93\,[0.85, 1.01]$ & $128$ & --                  & $0$   \\
JP $\times$ Animation & $0.34\,[0.30, 0.39]$ & $136$ & $2.02\,[1.78, 2.30]$ & $205$ \\
\bottomrule
\end{tabular}
\caption{Signature ORs refit within Film and TV strata. $n$ is the number of unique titles in the combination. Dashes mark combinations that are empty by construction.}
\label{tab:film_tv_stratified}
\end{table}

\subsection{Case Study: Japanese Animation}
\label{sec:anime_note}
The JP $\times$ Animation interaction shows no lift (OR $0.93$, $[0.86, 1.01]$). This goes against the common belief that anime carries Japan's cross-border success \citep[e.g.,][]{hoskins1988reasons}. We examine the case because it shows how genre tagging and our outcome shape what the signatures can capture.

First, the Animation main effect in $D_{\text{main}}$ comes from mass-market Western animation. US-origin Animation titles reach a Top-10 in $30\%$ of observations, and Japanese-origin Animation titles in only $6.8\%$, roughly a quarter of the US rate. Animation makes up $41\%$ of Japanese titles in the panel but reaches national Top-10 lists far less often than US animation.

Second, TMDB's tagging policy \citep{tmdb_bible_movie} links anime to other genres. Animation, Documentary, and Family must be applied whenever relevant, while other genres are limited to two or three ``most relevant'' tags chosen by editors. Kid-friendly anime therefore carries both Animation and Family tags. Of Japanese \textit{Family} titles, $65\%$ are also tagged Animation, but most JP $\times$ Family hits (OR $1.49$) come from Japanese-American co-productions of Japanese game franchises (\textit{The Super Mario Bros.\ Movie}, the \textit{Sonic the Hedgehog} films). Among pure-origin titles the top entries are kid-friendly anime (\textit{Pok\'emon the Movie}, \textit{Stand by Me Doraemon 2}, \textit{Pok\'emon Concierge}). Of Japanese \textit{Action} titles, $36\%$ are also Animation, but the top pure-origin entries are live-action (\textit{Bullet Train Explosion}, \textit{Demon City}, \textit{Godzilla Minus One}). JP $\times$ Thriller is almost entirely live-action ($9\%$ Animation overlap).

The null JP $\times$ Animation interaction and the positive JP $\times$ Family interaction do not contradict each other. Animation as a whole shows no lift, but its Family-tagged subset carries part of the JP $\times$ Family lift. The same overlap occurs elsewhere, because a title with several tags counts toward several combinations. \textit{Bullet Train Explosion}, for example, sits in both JP $\times$ Action and JP $\times$ Thriller. Because TMDB does not designate a primary genre, we cannot re-code titles by primary genre and leave this to future work.

Third, our outcome counts breadth of placement. An anime with a devoted audience below the Top-10 threshold counts as zero. The common belief about anime describes depth of fandom, which this measure does not capture.

Finally, the format split explains the null pooled coefficient. Anime films sit below baseline (OR $0.34$), while anime TV series sit above it (OR $2.02$). The pooled null averages two opposite effects. Anime series travel well in mainstream Top-10 terms, and anime films do not.

\section{Consumer-Side Reception: How Domestic-Strong Markets Diverge}
\label{sec:asymmetries}

The barrier-reduction account expects mass distribution to weaken the cultural discount and make reception converge across markets. The two-sided FE baseline of \S\ref{sec:hit_results} summarizes each market with a single coefficient. Consumer FE alone reach AUC $0.550$, well below the $0.660$ of origin FE. This smaller lift does not mean that market differences are negligible. A single coefficient can hide qualitatively different reception patterns. We examine the consumer side in two steps, first the general pattern across $93$ markets (\S\ref{sec:reception_general}) and then the markets with the largest domestic shares (\S\ref{sec:reception_asymmetry}).

\subsection{General Reception Patterns}
\label{sec:reception_general}
To compare reception across markets, we define two market-level signals from the full weekly charts for the $93$ countries with full temporal coverage. Russia is excluded because of its $35$-week sample. Netflix's official global Top-10 ranks titles by total viewing hours. Markets with many subscribers therefore dominate it, and how much each one weighs is not observable. To track how titles spread across borders, we instead build a weekly global Top-10 that weights every national chart equally, by summing rank scores ($11$ minus rank) across the $94$ national charts. A title in this list for at least two weeks is a \textit{global hit}. For each market, \textit{hit coverage} is the share of foreign global hits, those not produced in that market, that also reach its national Top-10. \textit{Lag} is the mean number of weeks between a title's first week in the global Top-10 and its first appearance in the market's Top-10, with positive values meaning later arrival. Figure~\ref{fig:main_two_panel}(b) plots both.

Hit coverage ranges from $43\%$ (Japan) to over $95\%$, with a median near $93\%$. Lag ranges from $-1.2$ to $+2.69$ weeks (Korea), and most markets are within $\pm 1$ week of the global debut. The regional structure appears mainly in hit coverage. Markets with lower coverage concentrate in East, Southeast, and South Asia (Japan, Korea, Taiwan, Vietnam, Indonesia, Thailand, India), plus the United States, all markets with established local content traditions. High coverage clusters in smaller markets with minimal domestic production (Portugal, Panama, Cyprus, Mauritius, Bahrain). Lag is more diffuse. Korea is at the extreme and Oman next, with a secondary cluster of small Latin-American markets (Paraguay, Guatemala, Ecuador, Uruguay). Most markets receive most foreign global hits quickly, and the exceptions cluster in Asia.

Many of these markets also have strong domestic production. To test this link, we correlate each market's domestic-origin share of weekly Top-10 slots with its hit coverage, and find $r = -0.67$ ($p < 10^{-12}$). Part of this correlation is mechanical. Each week has only $10$ slots, and domestic titles that fill more of them leave fewer for global hits. We therefore do not read its size as a measure of selectivity. The more telling result is that markets with similarly high domestic shares receive foreign content in qualitatively different ways.

\subsection{Selective Reception Among Domestic-Strong Markets}
\label{sec:reception_asymmetry}
To examine these differences, we look at the four domestic-strong markets, where domestic titles fill at least $40\%$ of the slots (Table~\ref{tab:domestic_strong}). Nearby cutoffs ($25\%$--$45\%$) select the same four markets, and other cutoffs change the set only gradually (\S\ref{appendix:domestic_share_sweep}). Korea has the panel's highest lag. Fewer than half of foreign global hits reach its chart ($47\%$), and those that do arrive $2.69$ weeks after their global debut on average. Japan has the panel's lowest coverage ($43\%$) with near-neutral lag. Global hits that enter Japan's chart arrive on time, but fewer than half ever do. The United States and India receive $68\%$ and $70\%$ of foreign global hits, within a week of their global debut on average. This is well below the panel median but well above Korea and Japan.

The slot limit alone cannot produce this ordering. Under that limit, coverage would fall as domestic share rises. Yet the United States has the highest domestic share and higher coverage than Korea or Japan. We call reception with such low coverage \textit{selective reception}. In Korea it is also delayed, while in Japan it is on time. Like the visibility measure of \S\ref{sec:hit_results}, these labels describe observed reception signals. They do not separate audience selectivity from market-specific release schedules, such as subtitling and dubbing windows or regional licensing rollouts.

\begin{table}[t]
\centering
\small
\begin{tabular}{lccc}
\toprule
Market & Dom.\ share (\%) & Hit cov.\ (\%) & Lag (wk) \\
\midrule
United States & $84$ & $68$ & $+0.63$ \\
South Korea & $64$ & $47$ & $\mathbf{+2.69}$ \\
Japan & $53$ & $\mathbf{43}$ & $+0.09$ \\
India & $45$ & $70$ & $0.00$ \\
\bottomrule
\end{tabular}
\caption{Reception signals for the four markets with $\ge 40\%$ domestic share. Bold marks panel extremes.}
\label{tab:domestic_strong}
\end{table}

\paragraph{Origin-consumer asymmetry.} Finally, we pair the origin-side signatures (\S\ref{sec:genre_origin}) with these reception patterns. The two sides do not align. Korea and Japan stand out on both sides, India exports narrowly but receives at moderate coverage, and the United States dominates its own charts while receiving foreign hits at about the same coverage as India. Strong domestic supply does not by itself predict how a market receives foreign content. The four domestic-strong markets show three reception patterns.

\section{Beyond Netflix: A Cross-Platform Check}
\label{sec:steam_check}

Everything so far rests on Netflix alone. The two findings we lean on most are the origin-and-consumer hierarchy and the small dyadic lift. To test whether they are artifacts of the platform, we replicate the model sequence of \S\ref{sec:hit_results} on another medium. We use Steam's game charts. Music charts such as Spotify's \citep{spotify_charts} do not suit an origin-based design, because origins resolve for only $63\%$ of unique artists and an artist's origin is itself unclear. Steam's regional top-seller charts \citep{steam_topsellers} give quarterly Top-20 snapshots for the $29$ markets with their own chart over 2021--2025. We resolve each game's origin to its developer's country. After merging the dyadic features, the panel has $364$ games, $35$ origins, and $28$ consumer markets (\S\ref{appendix:steam_scope}). The evaluation reuses the model code, grouped folds, and seed of the Netflix models.

Steam reproduces the Netflix pattern at a lower AUC level. The origin side again carries most of the lift over chance. Origin FE alone reach a grouped-game AUC of $0.618$ and consumer FE alone $0.515$, against $0.660$ and $0.550$ on Netflix. The two-sided baseline reaches $0.615$, within one fold SD ($0.037$) of origin FE alone, and adding geography raises it to $0.627$. The full dyadic block adds almost nothing more ($0.628$). Over the FE baseline alone, the dyadic block adds $+0.013$ on Steam and $+0.017$ on Netflix. Every Netflix variant shows the same ordering (e.g., $0.672 \rightarrow 0.684 \rightarrow 0.693$ under a Top-5 hit definition). The hierarchy and the small dyadic lift are not specific to Netflix, although one small panel cannot show that they hold on every platform.

The check has limits. Steam has no content block. The replication therefore covers the hierarchy and the dyadic block, and whether (origin, genre) signatures exist in games remains open. The outcome is coarser (quarterly Top-20 sellers versus weekly Top-10), and developer country differs from production origin in film and TV. Some findings are also tied to Netflix itself. The signatures partly reflect Netflix's own commissioning, since the strongest KR $\times$ Drama titles are Netflix Originals such as \textit{Squid Game}. The reception profiles partly reflect Netflix's competitive position. In Japan, for example, domestic services carry much of the anime and drama demand. We expect the structural findings to travel to other platforms, but the specific combinations may not.

\section{Discussion: Returning to the Theoretical Debate}
\label{sec:discussion}

The introduction posed two classical views of what global media do to cross-border cultural boundaries. The gravity tradition supplies the standard country-pair measures for testing them. We now review which parts of each account our estimates support, weaken, or suggest revising. The review stays within this paper's scope of one primary platform, ranked mainstream visibility, and descriptive estimates.

\paragraph{The barrier-reduction account is weakened, with one element supported.}
The barrier-reduction account expects mass distribution to erode the cultural discount and broaden exposure. On a streaming platform, delivering a title abroad costs little, although licensing still differs by country \citep{lobato2019netflix,aguiar2018netflix}. If the account held, origin baselines would be weak and reception would be similar across markets. We observe neither. Origin FE remain the single strongest predictor (AUC $0.660$ alone), and their rank ordering survives content controls (Spearman $\rho = 0.98$). The four domestic-strong markets show three different reception patterns (\S\ref{sec:reception_asymmetry}). One element of the account nonetheless holds. Global hits travel widely. The median market's chart takes in $93\%$ of foreign global hits, and small markets with little domestic production take in more than $95\%$. Where domestic production is strong, reception is uneven. Korea and Japan take in fewer than half of foreign global hits, and the United States and India about $70\%$. The cultural discount persists in these markets, even on a platform where delivery costs little.

\paragraph{The asymmetry-preservation account is supported in level but needs revision in structure.}
A steep origin hierarchy persists, consistent with the cultural-imperialism expectation \citep{schiller1976communication}. US content travels broadly at nearly flat rates across genres. The origin gap is also not a content-mix artifact. Controlling content leaves the origin ranking intact and slightly widens the spread of origin coefficients. Japan's baseline penalty grows by half once content is controlled, from $-0.48$ to $-0.73$ on the centered scale (\S\ref{appendix:fe_attenuation_table}). Its exports underperform \textit{despite} their genre portfolio. Two findings, however, revise this view. First, peripheral-origin export succeeds through narrow routes such as KR $\times$ Drama, JP $\times$ Action, and JP $\times$ Family. These routes are format-bound (\S\ref{sec:format_strat}) and market-dependent. KR $\times$ Drama, for example, is strongest in lower-access markets (\S\ref{appendix:access_stratified}). Second, domestic-strong markets differ in how they receive foreign hits (\S\ref{sec:reception_asymmetry}). Korea and Japan receive them selectively. Even the United States, the largest exporter, takes in about $70\%$ of foreign global hits, which a one-way-flow picture does not predict. Asymmetry persists but is organized by origin-genre-format combinations. Theories in this tradition could describe an origin's dominance as a portfolio of such combinations. \citet{jin2023netflix} points in a related direction, arguing that power over Korean production shifts to the global platform, which reshapes the genres that get made.

\paragraph{The small dyadic lift does not refute gravity.} The small lift of the dyadic block ($+0.013$ AUC over FE plus content) is our clearest negative result. It does not falsify gravity for cultural trade volumes \citep{tinbergen1962shaping,disdier2010bilateral,ferreira2013pop}. Two non-exclusive readings fit our evidence. The first is \textit{dilution}. Proximity shapes which country pairs exchange more hits. In the dyad-collapsed GLM, the proximity coefficients carry their expected signs and raise the deviance explained from $0.621$ to $0.750$. Yet only $8\%$ of the variance in hits lies between country pairs. The rest lies across titles within the same pair, which a pair-level variable cannot separate. Proximity therefore adds little to held-out title-level prediction. The second is \textit{stage-shift}. Gravity frictions may operate upstream, at licensing, catalog selection, and production financing \citep{lobato2019netflix}. These stages decide what is available where. At the on-platform hit stage, origin baselines and title content carry most of the predictive signal. Delivering a stream to a distant market costs no more than delivering it nearby, and the transport-cost rationale for gravity disappears. What ``distance'' can still capture is taste similarity between countries, which our language and social-connectedness terms measure only in part. The stage-shift reading is testable. Gravity should reappear when the outcome is catalog availability instead of hits. A similarly small dyadic lift appears on Steam's game charts (\S\ref{sec:steam_check}).

\paragraph{What the content block says to the cultural-discount tradition.}
The content block adds $+0.069$ AUC for any Top-10 entry and $+0.144$ for sustained hits. \citet{hoskins1988reasons} already noted that the discount is smaller for entertainment programming, mostly drama, than for news and other informative programming. They also tied particular formats to particular countries, such as Brazilian telenovelas and Japanese cartoons, but only as examples. Our signatures measure this link. They show where the discount is weaker than origin and genre alone predict: Korean Drama, strongest in TV series, and Japanese Action and Family films. The discount depends on the combination of origin, genre, and format. For cultural-flow modeling on platforms, we suggest a practical prescription: two-sided fixed effects first, content and its origin interactions as the substantive block, and dyadic gravity terms as a sensitivity.

\section{Limitations and Ethical Considerations}
\label{sec:limitations}
\subsection{Limitations}

\subsubsection{Data Limitations}
Top-10 rankings capture mainstream visibility and miss niche viewing. The data is strictly rank-only and weights every market's chart equally, whatever its number of subscribers. Access, such as pricing and broadband, is a confound separate from catalog licensing. \S\ref{appendix:access_robustness} bounds its share of the consumer FE and checks the core results within access levels. TMDB-derived content fields have uneven coverage (runtime $70\%$, original language $98.8\%$). The content block excludes TMDB's popularity-driven fields (\S\ref{sec:meta_enrichment}), but its genre tags are community-edited and could be enriched post hoc for popular titles, which would inflate the content gain. SCI is derived from Facebook friendships and does not cover the whole panel. Majority-religion match changes sign across origin regions (\S\ref{appendix:religion_strat}). It mostly reflects regional overlap between countries.

\subsubsection{Modeling Limitations}
The proximity variables in the dyadic block (geographic, social, communication, and historical-cultural) overlap substantially. This overlap is one reason we report the block as a sensitivity. The origin-side signatures (\S\ref{sec:genre_origin}) also point to what our content variables miss. These variables capture broad genre, runtime, and franchise structure, but not the format conventions, overseas-audience demand, and production-system regularities that plausibly carry the remaining signal. As the Animation case study shows (\S\ref{sec:anime_note}), our outcome captures mainstream Top-10 placement and misses engagement below the Top-10 threshold. TMDB's format-specific genre vocabularies limit how finely the format stratification (\S\ref{sec:format_strat}) can resolve format-genre combinations.

\subsubsection{Algorithmic and Supply-Side Confounds}
Netflix's algorithmic curation and country-specific licensing decisions are a pervasive confound. Licensing shapes what is available in each market, and curation shapes what is promoted. Top-10 lists and in-site promotion can steer more attention to titles that are already salient. The patterns in Sections~\ref{sec:hit_results}--\ref{sec:asymmetries} may therefore partly reflect algorithmic promotion of superstar content \citep{fleder2009blockbuster}. Separating these effects requires platform-internal recommendation data, which we do not have. More broadly, none of our estimates are causally identified. \textit{Signature} denotes an interaction-level association, and \textit{selective reception} a reception pattern. Each is relative to a model baseline, not a counterfactual claim.

\subsection{Ethical Considerations}
Reporting cross-border asymmetries invites readers to treat statistical visibility patterns as fixed traits of national cultures or national audiences, a view known as essentialism. Each of our three findings invites such a reading. The origin hierarchy can be read as a ranking of national creative quality (``Japanese content does not travel''). A signature such as KR $\times$ Drama can be reified into an innate trait (``Korea is a melodrama culture''). The reception profiles can be read as national audience character (``Korean viewers resist foreign content'').

These readings matter because platform data feeds back into supply. Commissioners who treat a period-specific signature as a formula typecast a national industry into its currently visible genre, and recommendation systems tuned to past hits narrow how audiences abroad imagine that origin. The pattern then becomes partly self-fulfilling and reinforces group stereotypes through the platform's own selection.

Our results resist all three readings. The hierarchy measures Top-10 placement, which mixes catalog availability, demand, and algorithmic exposure (\S\ref{sec:hit_results}), not creative quality. The signatures are unstable and conditional in ways essential attributes are not. They move across yearly windows (JP $\times$ Family loses its lift in 2024--25), they are format-bound (KR $\times$ Drama is strongest in TV serials; \S\ref{sec:format_strat}), and they vary across access strata (\S\ref{appendix:access_stratified}). The reception profiles describe chart signals that also reflect release schedules, licensing, and domestic competitors such as Japan's anime services (\S\ref{sec:steam_check}), not the dispositions of national audiences. ``Origin'' is itself a measurement choice. We take it from TMDB's production countries under our co-production rule, and $14.2\%$ of resolved titles are co-productions. We therefore use plain descriptive terms (\textit{selective}, \textit{delayed}) throughout and avoid ecological metaphors that would carry exoticizing connotations.

Hit-incidence rankings could be misused for discriminatory content filtering or targeted marketing that reinforces existing asymmetries. All data used here is publicly available and aggregated, with no individual-level information.

\section{Conclusion}
\label{sec:conclusion}
We characterized cross-border hit incidence on Netflix using nearly $440{,}000$ weekly Top-10 observations from $94$ countries over $236$ weeks. Three patterns organize the results. First, stable origin and consumer baselines carry most of the predictive signal. Title content adds a modest increment for any Top-10 entry and a much larger one for sustained hits, and dyadic proximity adds little once both baselines are controlled. Second, the residual structure is genre-localized. Three signatures, Korean Drama and Japanese Action and Family, hold up under dyadic controls and the removal of their top titles, though none stays significantly above baseline in every yearly window. Japanese Thriller rests on three titles, Indian Thriller disappears within films, and Japanese Animation shows no lift although anime accounts for $41\%$ of Japanese titles. Third, among the four markets with the strongest domestic supply, reception diverges. Korea and Japan receive fewer than half of foreign global hits, and those reaching Korea arrive nearly three weeks after their global debut. The United States and India receive about $70\%$ of them within a week on average.

For predicting which titles chart abroad on streaming platforms, the two-sided baselines carry most of the signal. Proximity still shapes which country pairs exchange more hits, but at the title level it adds little and belongs in the sensitivity analysis.

Substantively, the findings sit between the barrier-reduction and asymmetry-preservation accounts. What travels differs by origin. Korea concentrates its cross-border success in one genre, Japan spreads across several film genres, and India's one signature is conditional. Even the domestic-strong markets do not share one way of receiving foreign content. Platform distribution has carried global hits into most markets. It has not made audiences alike.

\subsection*{Data and Code Availability}
Netflix Top-10 rankings \citep{netflix_top10} and TMDB metadata are publicly accessible. Analysis code, data-collection scripts, and derived panels are available at \url{https://github.com/haewoon/what-crosses-borders-netflix}. Raw TMDB metadata is not redistributed under TMDB's terms, and the repository documents how to refetch it.

\section*{Acknowledgments}
Claude (Anthropic) was used to assist with revising and editing the text throughout the paper, and Claude Code was used to develop analysis code. Claude, GPT-5 mini, and Codex served as annotators in the origin audit (\S\ref{appendix:origin_audit}). The author adjudicated their disagreements and approved all corrections. All analyses, numbers, and claims were verified by the author.

\bibliography{main}

\clearpage
\appendix
\counterwithin*{table}{section}
\counterwithin*{figure}{section}
\renewcommand{\thetable}{\thesection\arabic{table}}
\renewcommand{\thefigure}{\thesection\arabic{figure}}

\section{Model Ordering and Hit-Definition Robustness}
\label{appendix:ordering}

\subsection{Per-Origin FE Coefficient Shift Table}
\label{appendix:fe_attenuation_table}
Table~\ref{tab:fe_attenuation} supports the discussion in \S\ref{sec:fe_mediation}. It reports centered origin-FE coefficients before and after title-level content controls for the eleven largest exporting origins.

\begin{table}[t]
\centering
\small
\setlength{\tabcolsep}{4pt}
\begin{tabular}{lccc}
\toprule
Origin & $\alpha_o$ FE only & $\alpha_o$ FE+content & Shift \\
\midrule
Spain (ES) & $+1.26$ & $+1.22$ & $0.96$ \\
United States (US) & $+1.19$ & $+1.42$ & $1.19$ \\
United Kingdom (GB) & $+1.02$ & $+1.17$ & $1.14$ \\
Canada (CA) & $+0.98$ & $+1.07$ & $1.09$ \\
Germany (DE) & $+0.81$ & $+1.03$ & $1.28$ \\
France (FR) & $+0.60$ & $+0.80$ & $1.32$ \\
China (CN) & $+0.28$ & $-0.00$ & $0.00^{\dagger\ddagger}$ \\
South Korea (KR) & $+0.19$ & $-0.02$ & $0.12^{\dagger\ddagger}$ \\
India (IN) & $+0.08$ & $-0.14$ & $1.71^{\dagger\ddagger}$ \\
Japan (JP) & $-0.48$ & $-0.73$ & $\mathbf{1.52}$ \\
Indonesia (ID) & $-1.10$ & $-1.19$ & $1.08$ \\
\bottomrule
\end{tabular}
\caption{Centered origin-FE coefficients before and after title-level content controls (eleven largest exporting origins by main-panel observation count). FE coefficient shift $= |\alpha_o^{\text{FE+content}}| / |\alpha_o^{\text{FE only}}|$; $> 1$ means the coefficient grows, $< 1$ that it shrinks. $^{\dagger}$CN, KR, and IN fall from above average to about or below average under content controls. Shift magnitudes are threshold-sensitive. $^{\ddagger}$Ratios are unstable when one of the two coefficients is near zero.}
\label{tab:fe_attenuation}
\end{table}

\subsection{Missingness Audit for Excluded Production-Scale Fields}
\label{appendix:missingness}
To test whether TMDB's cataloging completeness tracks popularity, we add presence flags for nine TMDB fields to the FE-only model. The fields are budget, revenue, runtime, cast and crew counts, production companies, production countries, original language, and release date. The flags alone lift grouped-by-title AUC from $0.674$ to $0.700$ ($+0.026$). For seven fields, titles with the field filled in have $1.2$--$3.5$ times the hit rate of titles without it. Titles with a listed production company, for example, are more than twice as likely to reach a Top-10. Revenue and runtime show ratios of $0.9$--$1.0$. Because completeness tracks popularity, we exclude production-scale fields from the main content block.

\subsection{Dyad-Collapsed Grouped-Binomial GLM}
To check that the dyadic estimates do not come from repeated rows of the same pair, we collapse $D_{\text{main}}$ to $5{,}488$ directed origin-consumer pairs and refit frequency-weighted grouped-binomial GLMs. Deviance explained relative to the null model rises from $0.548$ with origin FE alone to $0.621$ with both origin and consumer FE, $0.707$ with geography, and $0.750$ in the full block model. In raw terms, the full model lowers deviance from $39{,}889$ under the two-sided FE baseline to $26{,}302$. Table~\ref{tab:collapsed_full_coefficients} reports the coefficients of the full collapsed model. Geographic distance is clearly negative. Common language, social connectedness, and majority-religion match are clearly positive. The historical-cultural terms keep mixed residual associations once the other dyadic variables are held fixed. The dyadic association is therefore a pair-level pattern, not an artifact of repeated rows. On the row-level panel, adding the expanded metadata block, which includes the popularity-driven fields excluded from the main specification (\S\ref{sec:meta_enrichment}), strengthens the geographic-distance coefficient from $-0.128$ to $-0.155$, language match from $0.368$ to $0.432$, and SCI from $0.094$ to $0.105$.

\begin{table*}[t]
\centering
\small
\begin{tabular}{lrrr}
\toprule
Variable & Coef. & SE & OR \\ \midrule
Log geographic distance & $-0.128$ & $0.001$ & $0.880$ \\
Hofstede distance & $-0.006$ & $0.000$ & $0.994$ \\
Language match & $0.368$ & $0.002$ & $1.446$ \\
Lexicon similarity (LLS) & $0.057$ & $0.001$ & $1.059$ \\
Social connectedness (SCI) & $0.094$ & $0.001$ & $1.099$ \\
Log trade linkage & $-0.013$ & $0.001$ & $0.987$ \\
Colonial tie & $-0.085$ & $0.003$ & $0.918$ \\
Religion match & $0.508$ & $0.002$ & $1.662$ \\
\bottomrule
\end{tabular}
\caption{Collapsed full-block grouped-binomial GLM coefficients on $5{,}488$ origin-consumer pairs (full-block sensitivity adds Hofstede and LLS). The religion-match coefficient is region-heterogeneous and flips sign across exporter regions; see Table~\ref{tab:religion_origin_strat}.}
\label{tab:collapsed_full_coefficients}
\end{table*}

\subsection{Origin Inclusion Threshold Sensitivity}
\label{appendix:threshold_sweep}
The body restricts the panel to origins with at least $10$ resolved titles ($59$ origins). Table~\ref{tab:threshold_sweep} repeats the FE coefficient shift analysis at percentile cutoffs from the top $10\%$ of origins to all $96$. Four results hold at every cutoff. First, the rank correlation of origin coefficients stays between $0.91$ and $1.00$ (Spearman $\rho$). Second, content controls never compress the origin coefficients. The variance reduction is negative at every cutoff, from $-43\%$ to $-3\%$. Third, the Korean coefficient falls under content controls. It is above average before controls at every cutoff beyond the top $20\%$, and below average after controls up to the top-$60\%$ cutoff. Fourth, the Japanese coefficient grows, with a shift between $1.24$ and $3.26$. The Korean and Indian shift ratios depend on the threshold because their coefficients sit near zero. The body therefore reports only the directional and rank-correlation results.

\begin{table*}[t]
\centering
\small
\begin{tabular}{rrrcrrrr}
\toprule
Cutoff & $n_{\text{origins}}$ & $n_{\text{observations}}$ & Var.\ red.\ \% & $\rho_{\text{Spearman}}$ & KR shift & JP shift & IN shift \\
\midrule
top $10\%$  & $10$  & $792{,}190$   & $-42.6$  & $1.00$ & $2.24$ & $\mathbf{1.24}$ & $1.69$ \\
top $20\%$  & $19$  & $945{,}361$   & $-25.5$  & $0.99$ & $5.16$ & $\mathbf{1.27}$ & $2.04$ \\
top $30\%$  & $29$  & $1{,}043{,}383$ & $-17.0$ & $0.99$ & $1.21$ & $\mathbf{1.36}$ & $7.36$ \\
top $40\%$  & $38$  & $1{,}088{,}395$ & $-10.0$ & $0.98$ & $0.24$ & $\mathbf{1.45}$ & $2.76$ \\
top $50\%$  & $48$  & $1{,}117{,}783$ & $-10.3$ & $0.98$ & $0.08$ & $\mathbf{1.56}$ & $1.34$ \\
top $60\%$  & $58$  & $1{,}133{,}221$ & $-10.1$ & $0.98$ & $0.05$ & $\mathbf{1.56}$ & $1.26$ \\
top $70\%$  & $67$  & $1{,}138{,}623$ & $-2.8$ & $0.98$ & $0.09$ & $\mathbf{1.62}$ & $0.67$ \\
top $80\%$  & $77$  & $1{,}141{,}244$ & $-2.7$ & $0.98$ & $0.42$ & $\mathbf{1.90}$ & $0.17$ \\
top $90\%$  & $86$  & $1{,}142{,}365$ & $-11.5$ & $0.94$ & $0.43$ & $\mathbf{2.65}$ & $0.25$ \\
all $96$    & $96$  & $1{,}143{,}303$ & $-5.5$ & $0.91$ & $0.41$ & $\mathbf{3.26}$ & $0.24$ \\
\midrule
$\ge 10$ titles (\textit{main panel}) & $59$ & $1{,}134{,}151$ & $-8.7$ & $0.98$ & $0.12$ & $\mathbf{1.52}$ & $1.71$ \\
\bottomrule
\end{tabular}
\caption{Origin-inclusion threshold sweep for the FE coefficient shift analysis. Cutoff restricts to the top $X\%$ of origins by resolved-title count.}
\label{tab:threshold_sweep}
\end{table*}

\subsection{Top-Origin Removal Sensitivity}
\label{appendix:top_origin_removal}
To check that the hierarchy does not rest on the largest exporters, Table~\ref{tab:top_origin_removal} drops them in turn. Without the top three (US, GB, KR), the two-sided FE-only grouped-by-title AUC is $0.694$. Without the top five, adding JP and ES, it is $0.684$. Substantial origin-and-consumer structure remains after the headline exporters are removed.

\begin{table*}[t]
\centering
\small
\begin{tabular}{lcccc}
\toprule
Removal set & Origins dropped & $N$ observations & origin FE only & origin + consumer FE \\ \midrule
Baseline ($D_{\text{main}}$) & -- & $1{,}134{,}151$ & $0.658$ & $0.674$ \\
Drop US & US & $776{,}473$ & $0.668$ & $0.683$ \\
Drop top-3 & US, GB, KR & $619{,}954$ & $0.676$ & $0.694$ \\
Drop top-5 & US, GB, KR, JP, ES & $518{,}398$ & $0.662$ & $0.684$ \\
\bottomrule
\end{tabular}
\caption{FE-model AUC after dropping the largest exporting origins (hit-balanced folds, as for the dyadic rows of Table~\ref{tab:hit_prediction}).}
\label{tab:top_origin_removal}
\end{table*}

\subsection{Hit-Definition, Debut-Window, and Subset Sensitivities}
\label{appendix:hit_sensitivities}
Tighter Top-$k$ definitions preserve the FE $\rightarrow$ FE$+$geography $\rightarrow$ full-dyadic ordering. AUC rises $0.672 \rightarrow 0.684 \rightarrow 0.693$ under Top-5 and $0.673 \rightarrow 0.689 \rightarrow 0.699$ under Top-3, with positive deltas in all five grouped-by-title folds in both cases. The ordering therefore does not depend on the permissive Top-10 threshold. Removing Russia, which has only $35$ of $236$ weeks, gives $0.671 \rightarrow 0.681 \rightarrow 0.688$. The FE-to-geography step is preserved, and the non-geographic blocks add $+0.007$.

To address unequal exposure windows more directly, we rebuild the outcome from each title's \textit{global} first observed week and count a hit only within $8$ weeks of it. To reduce left truncation, titles enter this sample only after a $12$-week burn-in. Absolute discrimination falls for the FE-only and geography models, but the ordering survives. Grouped-by-title AUC rises from $0.658$ (FE only) to $0.678$ with geography and $0.687$ in the full model.

To check catalog availability from the supply side, we build a conservative Netflix Originals proxy from TMDB homepage and production-company metadata. It covers $2{,}246$ titles, about $22\%$ of the matched titles. On this subset, grouped-by-title AUC again rises from $0.677$ (FE only) to $0.687$ with geography and $0.694$ in the full model.

Finally, we restrict the panel to single-origin titles, which removes all duplicated co-production rows ($N = 814{,}838$ observations; $8{,}760$ titles). Grouped-by-title AUC rises from $0.708$ (FE only) to $0.725$ with geography and $0.733$ in the full model, with positive deltas in all five folds. Counting co-productions once per origin therefore affects levels more than the ordering.

\subsection{CV Design and Calibration Diagnostics}
\label{appendix:cv_calibration}
\begin{figure*}[t]
    \centering
    \includegraphics[width=\textwidth]{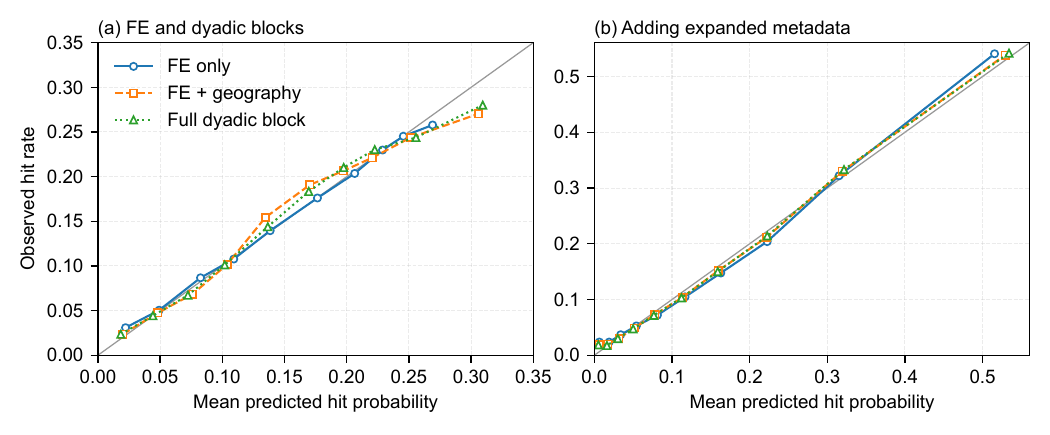}
    \caption{Calibration diagnostics for the grouped-by-title model sequence. (a) FE, FE$+$geography, and the full dyadic block. (b) The same sequence with an expanded metadata block that includes the popularity-driven fields excluded from the main specification. Calibration moves with discrimination.}
    \label{fig:appendix_calibration}
\end{figure*}

\begin{figure}[t]
    \centering
    \includegraphics[width=\columnwidth]{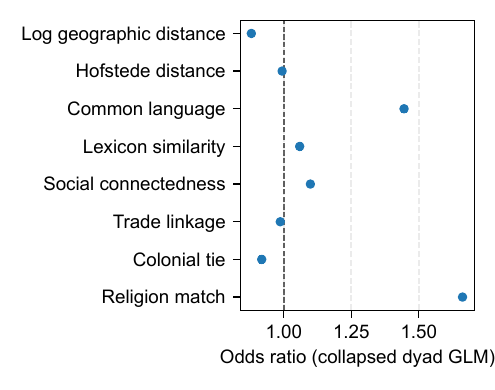}
    \caption{Odds-ratio view of collapsed full-block dyad coefficients with $95\%$ CIs. Diagnostic only. The dyadic regressors remain correlated.}
    \label{fig:collapsed_coef_plot}
\end{figure}

In the hit-balanced CV run behind the dyadic rows of Table~\ref{tab:hit_prediction}, AUC rises from $0.500$ (intercept) to $0.674$ (two-sided FE), $0.684$ with geography, and $0.691$ in the full block model. A time-blocked split by contiguous debut cohorts preserves the ordering ($0.674 \rightarrow 0.686 \rightarrow 0.694$). The dyadic signal is stable under both title-held-out and time-held-out evaluation. Figure~\ref{fig:appendix_calibration} shows that calibration tracks discrimination across the sequence. Figure~\ref{fig:collapsed_coef_plot} shows Table~\ref{tab:collapsed_full_coefficients} as odds ratios with $95\%$ CIs.

\subsection{Sustained-Hit Sensitivity}
\label{appendix:sustained_hit}
Section~\ref{sec:sustained_hit} reports the $D_{\text{main}}$ fit. FE-only AUC is $0.676$ for any Top-10 entry and $0.688$ for hits lasting at least $4$ weeks. FE-plus-content AUC is $0.745$ and $0.831$. Adding the dyadic block raises these slightly, to $0.759$ and $0.844$ in this CV run (Table~\ref{tab:hit_prediction} reports $0.758$ from the hit-balanced run), in line with the small dyadic lift in \S\ref{sec:hit_dyadic_sensitivity}.

\section{Origin $\times$ Genre Signature Robustness}
\label{appendix:signatures}

\subsection{Representative Titles per Signature}
\label{appendix:representative_titles}
Table~\ref{tab:representative_titles} reports the pure-origin titles with the most cross-border weekly Top-10 appearances within each of the five signatures.
\begin{table*}[t]
\centering
\small
\begin{tabular}{llrl}
\toprule
Combination & Title & CB appearances & Notes \\
\midrule
KR $\times$ Drama    & \textit{Squid Game} (TV)                         & 3{,}213 & \\
KR $\times$ Drama    & \textit{All of Us Are Dead} (TV)                 &   617   & \\
KR $\times$ Drama    & \textit{Alchemy of Souls} (TV)                   &   598   & \\
JP $\times$ Action   & \textit{Bullet Train Explosion}                  &   183   & \\
JP $\times$ Action   & \textit{Demon City}                              &   166   & \\
JP $\times$ Action   & \textit{Godzilla Minus One}                      &   130   & \\
JP $\times$ Thriller & \textit{Bullet Train Explosion}                  &   183   & $n=46$ \\
JP $\times$ Thriller & \textit{Demon City}                              &   166   & $n=46$ \\
JP $\times$ Thriller & \textit{Re/Member}                               &    32   & $n=46$ \\
JP $\times$ Family   & \textit{Pok\'emon the Movie: Secrets of the Jungle} & 48 & also Anim. \\
JP $\times$ Family   & \textit{Stand by Me Doraemon 2}                  &    40   & also Anim. \\
JP $\times$ Family   & \textit{Pok\'emon Concierge} (TV)                &    26   & also Anim. \\
IN $\times$ Thriller & \textit{Jewel Thief -- The Heist Begins}        &   138   & \\
IN $\times$ Thriller & \textit{Chor Nikal Ke Bhaga}                     &   136   & \\
IN $\times$ Thriller & \textit{Jawan: Extended Cut}                     &   110   & \\
\bottomrule
\end{tabular}
\caption{Top three pure-origin titles per signature. ``CB appearances'' sums weekly Top-10 entries across consumer markets excluding the title's origin. ``also Anim.'' marks titles also obligatorily tagged Animation per TMDB policy. ``$n=46$'' marks the combination's total pure-origin title count in $D_{\text{main}}$.}
\label{tab:representative_titles}
\end{table*}

\subsection{Robustness of the Origin $\times$ Genre Signatures and Sustained-Hit Pattern}
\label{appendix:carveout_sweep}
The FE coefficient shift magnitudes depend on the origin threshold (Table~\ref{tab:threshold_sweep}). To check whether the two main findings beyond the FE models depend on it too, Table~\ref{tab:carveout_robustness} reports the key origin-genre interaction ORs (\S\ref{sec:genre_country}) and the binary-versus-sustained gain ratio (\S\ref{sec:sustained_hit}) across origin-inclusion cutoffs up to the full Netflix panel. Both findings hold across the sweep.

\begin{table*}[t]
\centering
\small
\begin{tabular}{rrrrrrrr}
\toprule
Cutoff & $n_{\text{orig}}$ & KR $\times$ Drama & JP $\times$ Action & JP $\times$ Thr. & JP $\times$ Fam. & IN $\times$ Thr. & sus.\ gain $/$ binary gain \\
\midrule
top $30\%$ & $29$  & $1.76$ & $1.55$ & $1.66$ & $1.45$ & $1.18$ & $2.15\times$ \\
top $50\%$ & $48$  & $1.75$ & $1.54$ & $1.64$ & $1.47$ & $1.16$ & -- \\
top $60\%$ & $58$  & -- & -- & -- & -- & -- & $2.09\times$ \\
top $70\%$ & $67$  & $1.75$ & $1.53$ & $1.62$ & $1.49$ & $1.15$ & -- \\
all $96$   & $96$  & $1.75$ & $1.53$ & $1.62$ & $1.49$ & $1.15$ & $2.10\times$ \\
\midrule
$\ge 10$ titles (\textit{main panel}) & $59$ & $\mathbf{1.75}$ & $\mathbf{1.53}$ & $\mathbf{1.62}$ & $\mathbf{1.49}$ & $\mathbf{1.15}$ & $\mathbf{2.08\times}$ \\
\bottomrule
\end{tabular}
\caption{Signature interaction ORs and sustained-hit gain ratio across origin-inclusion cutoffs. Dashes mark cutoffs where that quantity was not computed. $D_{\text{main}}$'s $\ge 10$-title filter selects a different origin set than the percentile-rank cutoffs and is listed separately.}
\label{tab:carveout_robustness}
\end{table*}

\subsection{Multiple-Comparison Correction and Dyadic-Control Sensitivity for the Signature Combinations}
\label{appendix:carveout_fdr}
We test $36$ origin-genre interactions ($3$ origins $\times$ $12$ genres) on $D_{\text{main}}$. After Benjamini--Hochberg FDR correction across all $36$, $33$ are significant at $q = 0.05$. All five signatures in \S\ref{sec:genre_origin} survive: KR $\times$ Drama and JP $\times$ Action (BH-adjusted $p < 10^{-15}$), JP $\times$ Thriller ($p \approx 1 \times 10^{-10}$), JP $\times$ Family ($p \approx 4 \times 10^{-12}$), and IN $\times$ Thriller ($p \approx 1 \times 10^{-3}$). Five further positive interactions also survive, each resting on $5$ to $32$ titles. JP $\times$ Documentary ($3.19$, $[2.36, 4.32]$) rests on one title among five, \textit{Missing: The Lucie Blackman Case}. KR $\times$ Animation ($1.47$, $[1.25, 1.75]$) draws most of its hits from co-produced Western series and films. JP $\times$ Horror ($1.43$, $[1.22, 1.68]$) and KR $\times$ Adventure ($1.41$, $[1.24, 1.62]$) each take most of their hits from three titles. IN $\times$ Horror ($1.21$, $[1.03, 1.43]$) rests on $16$ titles. The other $23$ significant combinations are negative. The signature findings therefore survive multiple-comparison correction.

We also refit the interaction model with the dyadic block on $D_{\text{main}}$: geography, common language, social connectedness, trade, colonial tie, and religion match. Missing SCI, Hofstede, and LLS values are filled with the panel median (Table~\ref{tab:co_production_and_coverage}). All five signatures remain significant after BH-FDR correction: KR $\times$ Drama (OR $1.77$, $[1.65, 1.89]$), JP $\times$ Action ($1.54$, $[1.42, 1.68]$), JP $\times$ Thriller ($1.63$, $[1.41, 1.89]$), JP $\times$ Family ($1.50$, $[1.34, 1.68]$), and IN $\times$ Thriller ($1.15$, $[1.06, 1.25]$, BH-adjusted $p \approx 8 \times 10^{-4}$).

\subsection{Leave-Top-Title Robustness for the Signatures}
\label{appendix:leave_top_title}
For each signature, we refit the interaction model after removing its top one and top three pure-origin titles, ranked by cross-border weekly Top-10 appearances (Table~\ref{tab:representative_titles}). Removing the top three changes the signature OR by $0.04$ for KR $\times$ Drama ($1.75 \to 1.71$), $0.29$ for JP $\times$ Action ($1.53 \to 1.24$), and $0.10$ for JP $\times$ Family ($1.49 \to 1.39$). All three remain significantly above $1$. IN $\times$ Thriller falls from $1.15$ to $1.07$ ($[0.98, 1.16]$) and is no longer significant. JP $\times$ Thriller moves most. The combination has $46$ pure-origin titles, and dropping its top three (\textit{Bullet Train Explosion}, \textit{Demon City}, and \textit{Re/Member}) takes the OR from $1.62$ to $0.72$ ($[0.59, 0.88]$), below baseline. Its whole lift rests on these three titles.

\subsection{Signature Evolution Across Yearly Windows}
\label{appendix:signature_evolution}
To assess the temporal stability of the signatures, we assign each title first observed between July 2021 and July 2025 to one of four $12$-month windows by its first observed week. We then refit the interaction model within each window (Table~\ref{tab:longitudinal_carveouts}). $N$ falls across windows, from $355$K to $201$K. Fewer new titles enter the charts in later windows, and the first window is also inflated by titles that debuted before the panel began.

The windows show three patterns. First, KR $\times$ Drama is above baseline in three of four windows. The 2022--23 window is below baseline ($0.79$), and the magnitude swings considerably. Second, the Japanese film signatures hold only in some windows. JP $\times$ Action is above baseline only in the middle two windows and null in 2021--22 and 2024--25. JP $\times$ Family is above baseline in the first three windows and null in 2024--25 ($0.63$). Third, JP $\times$ Thriller and IN $\times$ Thriller emerge later and intermittently. In 2021--22, JP $\times$ Thriller is null and IN $\times$ Thriller is below baseline. JP $\times$ Thriller is above baseline from 2022--23 onward and becomes the strongest combination by 2024--25. IN $\times$ Thriller is above baseline in 2022--23 and 2024--25 but null in 2023--24.

We would call a combination persistent only if its OR were significantly above $1$ in every window, and none is. The magnitudes also fluctuate between windows. We attribute part of this to the changing panel composition. JP $\times$ Thriller's 2024--25 peak rests on two of the three titles whose removal takes its main-panel OR below baseline, \textit{Bullet Train Explosion} and \textit{Demon City} (\S\ref{appendix:leave_top_title}). The third, \textit{Re/Member}, first charted in 2022--23.

The 2021--22 window has $1.8$ times as many rows as 2024--25, partly because of these earlier debuts and partly because of residual COVID-era consumption. The weakness of the two later-emerging combinations in 2021--22 may therefore partly reflect period-specific consumption alongside content-pipeline development.

\begin{table*}[t]
\centering
\small
\begin{tabular}{lcccc}
\toprule
Signature & 2021--22 & 2022--23 & 2023--24 & 2024--25 \\
\midrule
KR $\times$ Drama    & $2.42\,[2.05,2.86]$ & $0.79\,[0.69,0.90]$ & $1.78\,[1.54,2.05]$ & $\mathbf{2.52\,[2.14,2.96]}$ \\
JP $\times$ Action   & $0.99\,[0.83,1.17]^{\dagger}$ & $2.00\,[1.55,2.57]$ & $\mathbf{2.21\,[1.89,2.58]}$ & $1.08\,[0.81,1.43]^{\dagger}$ \\
JP $\times$ Thriller & $0.71\,[0.49,1.03]^{\dagger}$ & $1.75\,[1.16,2.65]$ & $1.59\,[1.12,2.25]$ & $\mathbf{10.01\,[7.36,13.60]}$ \\
JP $\times$ Family   & $1.40\,[1.15,1.69]$ & $1.54\,[1.15,2.06]$ & $\mathbf{2.11\,[1.72,2.60]}$ & $0.63\,[0.39,1.02]^{\dagger}$ \\
IN $\times$ Thriller & $0.78\,[0.62,0.96]$ & $\mathbf{1.60\,[1.36,1.88]}$ & $1.09\,[0.90,1.32]^{\dagger}$ & $1.47\,[1.24,1.75]$ \\
\midrule
$N$ observations & $354{,}799$ & $235{,}917$ & $236{,}079$ & $201{,}114$ \\
\bottomrule
\end{tabular}
\caption{Signature ORs ($95\%$ CIs) across four $12$-month windows. $^{\dagger}$~CI includes $1$.}
\label{tab:longitudinal_carveouts}
\end{table*}

\subsection{Consumer $\times$ Genre Selectivity}
\label{appendix:consumer_genre}
The signatures concern origins. The reverse question is whether consumer markets favor or avoid foreign content of particular genres. We add consumer-by-genre interactions for eight markets: the four largest-domestic-share markets (KR, JP, US, IN) and four other high-volume markets (MX, BR, PT, BE). Of the $96$ interactions, $30$ survive BH-FDR at $q = 0.05$, with ORs from $0.20$ to $1.92$ and no single dominant combination. Foreign Drama is under-imported in Korea (OR $0.75$) and the United States ($0.75$), consistent with domestic Drama taking Top-10 slots from foreign Drama. Mexico ($1.45$) and Brazil ($1.19$) import more of it. Korea imports more foreign Action ($1.72$), Thriller ($1.62$), and Horror ($1.48$), and less foreign Comedy ($0.68$), Family ($0.53$), and Documentary ($0.27$). Japan imports more foreign Horror ($1.92$), Adventure ($1.66$), and Thriller ($1.42$), and less foreign Romance ($0.60$), Animation ($0.59$), and Documentary ($0.20$). The United States imports less foreign Drama, Comedy ($0.64$), and Romance ($0.58$). Selective reception in Korea and Japan (\S\ref{sec:reception_asymmetry}) also differs by genre. Both import foreign Thriller and Horror more readily than foreign Drama or Documentary.

\section{Consumer-Market Access Robustness}
\label{appendix:access_robustness}

Economic and infrastructural access to Netflix, such as subscription pricing and broadband and device penetration, is distinct from catalog availability. The Originals-only and debut-window designs above address availability. This appendix measures access. Netflix does not disclose country-level subscriber counts, and third-party estimates are methodologically opaque. We therefore use reproducible public measures.

From the World Bank's World Development Indicators \citep{worldbank_wdi}, we take fixed-broadband subscriptions per $100$ people, internet users as a share of population, and GDP per capita, each at its most recent 2021--2024 value. We add the monthly Netflix Standard-plan price in USD from a January 2023 archival snapshot \citep{netflix_prices}, an affordability ratio (annualized Standard price over GDP per capita), and an indicator for the twelve markets where the ad-supported tier launched in November 2022 \citep{netflix_ads2022}. These measures cover $93$ or $94$ of the $94$ markets. Russia lacks a price observation. The three French overseas departments take metropolitan-France values, matching their Netflix storefront, and Taiwan takes national-statistics values.

\subsection{How Much of the Consumer FE Is Access?}
\label{appendix:access_fe_decomposition}
The consumer FE $\gamma_c$ combines access, catalog depth, localization, and market receptivity (\S\ref{sec:hit_results}). To bound the access component, we regress each market's centered consumer-FE estimate from the FE-only model on the standardized access measures. In univariate fits, Standard price reaches $R^2 = 0.103$, log affordability $0.044$, log GDP per capita $0.034$, broadband penetration $0.002$, internet share $0.006$, and the ad-tier indicator $0.007$. All six together reach $R^2 = 0.234$ (adjusted $0.179$). Measured access therefore accounts for about a quarter of the consumer-FE variance. The measures are coarse proxies, and the true share of access could be larger. The coefficient signs are as expected. A market's consumer FE is modestly higher in richer, higher-price markets and lower where the service is expensive relative to income.

\subsection{Access-Stratified Model Ordering and Signatures}
\label{appendix:access_stratified}
We split the consumer markets into terciles of broadband penetration ($94$ markets) and, separately, of affordability ($93$, since Russia lacks a price observation). Within each tercile, we refit the FE-only and FE-plus-content models and the interaction model with dyadic controls. Because origin and consumer FE are re-estimated within each tercile, access differences between terciles cannot drive the within-tercile estimates. Table~\ref{tab:access_stratified} reports the results.

Three patterns hold. First, the model ordering is preserved in all six strata. Content adds $+0.063$ to $+0.084$ AUC over the FE-only baseline. These gains are not directly comparable to the pooled $+0.069$, because the within-stratum baselines differ from the pooled one. Second, JP $\times$ Action is significant in all six strata, with ORs of $1.31$--$1.71$. Third, KR $\times$ Drama is strongest in the lowest-access tercile. Its OR is $2.07$ in the low-broadband tercile, against $1.57$ in the middle and $1.54$ in the high tercile. The affordability split shows the same pattern, $2.03$ where Netflix is least affordable against $1.51$ where it is most affordable. The KR $\times$ Drama lift holds in every stratum but is largest in lower-access, lower-income markets. Of the other signatures, JP $\times$ Family is significant in four strata and null in the two lowest-access ones, and IN $\times$ Thriller is significant in two.

\begin{table*}[t]
\centering
\small
\begin{tabular}{llrrrrr}
\toprule
Split & Tercile & FE AUC & $+$content & $\Delta$ & KR $\times$ Drama & JP $\times$ Action \\
\midrule
Broadband & low  & $0.643$ & $0.727$ & $+0.084$ & $2.07\,[1.87, 2.30]$ & $1.34\,[1.16, 1.54]$ \\
Broadband & mid  & $0.685$ & $0.755$ & $+0.070$ & $1.57\,[1.38, 1.77]$ & $1.69\,[1.45, 1.96]$ \\
Broadband & high & $0.702$ & $0.768$ & $+0.065$ & $1.54\,[1.35, 1.76]$ & $1.64\,[1.40, 1.92]$ \\
\midrule
Affordability & most aff.  & $0.695$ & $0.758$ & $+0.063$ & $1.51\,[1.33, 1.73]$ & $1.64\,[1.41, 1.92]$ \\
Affordability & mid        & $0.675$ & $0.755$ & $+0.081$ & $1.63\,[1.44, 1.84]$ & $1.71\,[1.46, 2.00]$ \\
Affordability & least aff. & $0.645$ & $0.728$ & $+0.083$ & $2.03\,[1.83, 2.25]$ & $1.31\,[1.15, 1.51]$ \\
\bottomrule
\end{tabular}
\caption{Access-stratified results across consumer-market terciles ($31$--$32$ markets each). AUC columns: $5$-fold grouped-by-title CV means for the FE-only and FE-plus-content specifications refit within the stratum. OR columns: signature interactions with dyadic controls within the stratum (pooled ORs: KR $\times$ Drama $1.77$, JP $\times$ Action $1.54$; \S\ref{appendix:carveout_fdr}). ``most aff.''\ marks the tercile where the Standard plan is cheapest relative to GDP per capita.}
\label{tab:access_stratified}
\end{table*}

\section{Cross-Platform Scope Check: Steam}
\label{appendix:steam_scope}

This appendix details the Steam panel and evaluation behind \S\ref{sec:steam_check}. The panel covers Top-20 rank snapshots at $20$ quarterly dates from February 2021 to November 2025, which closely matches the Netflix window. It includes the $29$ markets for which Steam publishes a regional chart. Requests for other country codes return the United States chart. Origin is the game developer's country, resolved through a manually curated developer-to-country mapping. Games with several developer countries contribute one row per origin, as co-productions do on Netflix. As in the Netflix panel, rows are (game, origin, consumer) triples with domestic markets ($c = o$) excluded, and a hit means the game appears at least once in that market's chart. The panel has $11{,}104$ rows over $364$ games, $35$ origins, and $28$ consumer markets (hit rate $35.7\%$), with the same eight dyadic features as the Netflix models. Merging the dyadic features drops China, the one chart market without dyadic coverage, and six games from developer countries outside the Netflix main panel (Cyprus, Estonia, Malta).

The evaluation mirrors the Netflix model sequence. We use the same model code, five grouped-by-game folds, and the same seed, with five specifications: origin FE only, consumer FE only, two-sided FE, FE plus geography, and the full dyadic block. Origin FE alone reach $0.618$ (fold SD $0.037$) and consumer FE alone $0.515$ ($0.010$). Origin FE alone beat consumer FE alone in all five folds. Geography adds $+0.012$ AUC over the two-sided FE and the full block adds $+0.013$, each positive in four of five folds. The full block adds essentially nothing beyond geography ($+0.001$).

Section~\ref{sec:steam_check} notes that music charts do not suit an origin-based design. Our Spotify Top-200 screening showed why. Artists move across nationality, residence, and label markets in ways that film and TV production companies do not, and MusicBrainz and Wikidata cover them unevenly. We therefore leave music outside the scope of the origin-based design.

\section{Reception, Dyadic Detail, and Data Quality}
\label{appendix:reception_detail}

\subsection{Origin-Subregion Diversity Map}
\label{appendix:subregion_map}
\begin{figure}[t]
    \centering
    \includegraphics[width=\columnwidth]{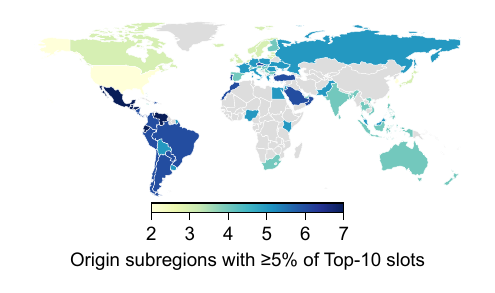}
    \caption{Origin-subregion diversity across the $94$ markets: count of UN M49-based origin subregions whose content fills $\ge 5\%$ of weekly Top-10 slots. Most markets receive $4$--$6$ subregions.}
    \label{fig:origin_subregion_diversity_map}
\end{figure}

Figure~\ref{fig:origin_subregion_diversity_map} visualizes the origin-subregion diversity measure (\S\ref{sec:hit_results}) across the $94$ consumer countries. The $15$ subregions follow the UN M49 scheme with two changes. Latin America and the Caribbean is split into its three intermediate regions (Caribbean, Central America, and South America). Australia and New Zealand and Melanesia (New Caledonia) form a single Oceania subregion.

\subsection{Domestic-Share Threshold Sensitivity for \S\ref{sec:reception_asymmetry}}
\label{appendix:domestic_share_sweep}
The body selects the four markets with a domestic-share cutoff of $40\%$. Table~\ref{tab:domestic_share_sweep} shows which markets enter at nearby cutoffs. The set (US, KR, JP, IN) is stable from $25\%$ through $45\%$. Lowering the cutoff to $20\%$ adds the United Kingdom (GB, domestic share $24.98\%$) and Thailand (TH, $21.2\%$). Raising it to $50\%$ drops India ($45.2\%$). Japan ($53.1\%$) stays through $50\%$ and drops at $55\%$. The four-market set holds over a wide range of cutoffs.

\begin{table}[t]
\centering
\small
\begin{tabular}{cl}
\toprule
Cutoff & Markets entering \\ \midrule
$\ge 0.20$ & US, KR, JP, IN, GB, TH \\
$\ge 0.25$ -- $\ge 0.45$ & US, KR, JP, IN \\
$\ge 0.50$ & US, KR, JP \\
$\ge 0.55$ & US, KR \\
\bottomrule
\end{tabular}
\caption{Markets entering the origin-consumer asymmetry across domestic-content-share cutoffs.}
\label{tab:domestic_share_sweep}
\end{table}

\subsection{Religion Match: Drop and Origin-Region Stratification}
\label{appendix:religion_strat}
Religion match has the largest dyadic coefficient in the collapsed-dyad GLM (Table~\ref{tab:collapsed_full_coefficients}, OR $\approx 1.66$). Two diagnostics bound how to read it.

First, dropping religion match from the full block lowers grouped-by-title AUC by about $0.003$, from $0.6914$ to $0.6886$. Religion match is therefore a small part of the residual dyadic block.

Second, the religion-match coefficient is not positive everywhere. Table~\ref{tab:religion_origin_strat} reports it within each origin region, using the collapsed-dyad GLM. It is positive for Middle East and North Africa (MENA) and Oceanian origins, near zero for North American and Latin American origins, and negative for East and Southeast Asian and European origins. The stratified fit cannot identify the coefficient for the three Sub-Saharan African origins, because some origin-consumer pairs are all hits or all misses. The table omits that region. It also omits South Asia, which has one origin (India).

We do not interpret these signs causally, but two explanations for the negative European coefficient are plausible. One is collinearity. Among European origins, Christian-majority status overlaps with European language clusters. Once language match is in the model, the residual religion coefficient may therefore flip sign. The other is market composition. European content disproportionately reaches Christian-majority markets that produce abundant local content, such as Latin America and North America. This lowers the marginal hit rate of foreign European content there. We therefore read religion match as a coarse proxy that captures different affinities in different exporter regions.

\begin{table*}[t]
\centering
\small
\begin{tabular}{lccc}
\toprule
Origin region & $N_{\text{origins}}$ & Religion-match coef. & Odds ratio \\ \midrule
MENA & $7$ & $+0.422$ & $1.52$ \\
Oceania & $2$ & $+0.164$ & $1.18$ \\
North America & $2$ & $+0.036$ & $1.04$ \\
Latin America / Caribbean & $6$ & $-0.071$ & $0.93$ \\
Europe & $27$ & $-0.126$ & $0.88$ \\
East / Southeast Asia & $11$ & $-0.127$ & $0.88$ \\
\bottomrule
\end{tabular}
\caption{Origin-region stratified collapsed-dyad GLM coefficients for majority-religion match.}
\label{tab:religion_origin_strat}
\end{table*}

\subsection{Origin Audit}
\label{appendix:origin_audit}
We audited the matched origins in two reviews. Metadata for re-matched titles was fetched in September and October 2026.

The first review covered every single-origin title that charted in at least $15$ markets ($2{,}313$ titles). Metadata flags, such as a gap between release and chart years or a title mismatch, marked $656$ candidates. Two large language models, Claude (Anthropic) and GPT-5 mini (OpenAI), labeled each candidate independently. They agreed on $83\%$ of the titles the first model marked as misassigned. The author resolved the disagreements against public sources such as Wikipedia and IMDb. The review corrected $130$ origins, $120$ of them in our study window ($2.5\%$ of weekly observations), and re-matched their metadata. Most were licensed titles matched to same-named productions from other countries.

The second review covered the titles the first review did not, most of which charted in only one or two markets. Several screens selected candidates: titles with no matched origin, chart labels shared by different works, co-production lists, records linked to a different work, and Film/TV mismatches. Each candidate was checked against original-language titles, TMDB records, chart markets, and production companies. Claude proposed the corrections, a second model (OpenAI Codex) re-checked a sample, and the author approved them. The review assigned an origin to $489$ titles that had none, changed it for $717$, and removed it for one. It also re-matched the metadata of $61$ titles linked to a different work and separated works that share one chart label, using the week and market of each entry, as for a Polish and an American film both listed as \textit{Mother's Day}.

\subsection{Matching and Coverage Diagnostics}
The final matching pass resolves the origin of $10{,}231$ of $10{,}749$ unique titles ($95.2\%$), covering $437{,}585$ of $439{,}660$ weekly Top-10 observations ($99.5\%$). The unmatched residual is thus concentrated in titles that chart rarely. Unmatched films appear in $1.5$ consumer countries on average, against $13.6$ for matched films. Unmatched TV titles appear in $1.7$, against $17.2$ for matched TV. In no region does the unmatched share exceed $1\%$ of weekly observations (Sub-Saharan Africa $0.9\%$, East and Southeast Asia $0.9\%$, Europe $0.5\%$). Of the $518$ unmatched titles, $496$ ($95.8\%$) fall into Netflix's \textit{Unknown} language-type bucket, and they appear in only $1.46$ consumer markets on average.

Co-productions account for $14.2\%$ of resolved titles and $12.5\%$ of weekly observations when each co-production counts once per origin (Table~\ref{tab:co_production_and_coverage}). Dyadic feature coverage on the $5{,}488$ directed origin-consumer pairs in $D_{\text{main}}$ is complete for geographic distance, language match, trade, colonial tie, and religion match. It is $86.9\%$--$91.4\%$ for Hofstede distance, LLS, and SCI. The code repository reports these matching diagnostics by region, language type, and content type.

\begin{table}[t]
\centering
\small
\begin{tabular}{lr}
\toprule
Diagnostic & Value \\ \midrule
\multicolumn{2}{l}{\textit{Co-production prevalence}} \\
\hspace{0.5em} Unique titles & $1{,}454 / 10{,}231 = 14.2\%$ \\
\hspace{0.5em} Weekly observations & $54{,}768 / 437{,}585 = 12.5\%$ \\
\midrule
\multicolumn{2}{l}{\textit{Dyadic feature coverage on $5{,}488$ pairs}} \\
\hspace{0.5em} Five other features & $100.0\%$ \\
\hspace{0.5em} Hofstede distance & $86.9\%$ \\
\hspace{0.5em} Lexicon similarity (LLS) & $88.9\%$ \\
\hspace{0.5em} Social connectedness (SCI) & $91.4\%$ \\
\bottomrule
\end{tabular}
\caption{Co-production prevalence (all resolved titles) and dyadic-feature coverage ($D_{\text{main}}$ pairs). The five other features are geographic distance, language match, trade, colonial tie, and religion match.}
\label{tab:co_production_and_coverage}
\end{table}

\subsection{Co-Production Country Sensitivity}
\label{appendix:coprod_sensitivity}
Origins follow TMDB's production countries, with one rule for co-productions. A listed country is kept only when a production company from that country is credited or the country's participation is documented (\S\ref{sec:meta_enrichment}). Table~\ref{tab:coprod_sensitivity} compares the headline results under this rule with results that keep TMDB's co-production lists as given. Among the pooled signature ORs, only Japanese Thriller depends on the rule. The pooled OR is $1.62$ with the rule against $2.54$ with TMDB's lists. The pooled ORs of the other signatures move by less than $0.1$, and every AUC by less than $0.01$.

\begin{table}[t]
\centering
\small
\begin{tabular}{lcc}
\toprule
Result & Our rule & TMDB lists \\ \midrule
$D_{\text{main}}$ origins & $59$ & $60$ \\
FE / FE$+$content AUC & $0.676$ / $0.745$ & $0.671$ / $0.740$ \\
Dyadic lift over FE$+$content & $+0.013$ & $+0.013$ \\
Origin-FE Spearman $\rho$ & $0.98$ & $0.98$ \\
KR $\times$ Drama & $1.75$ & $1.73$ \\
JP $\times$ Action & $1.53$ & $1.60$ \\
JP $\times$ Thriller & $1.62$ & $2.54$ \\
JP $\times$ Family & $1.49$ & $1.40$ \\
IN $\times$ Thriller & $1.15$ & $1.11$ \\
Sustained-hit gain ratio & $2.08\times$ & $2.08\times$ \\
\bottomrule
\end{tabular}
\caption{Headline results with our co-production rule and with TMDB's co-production lists. Spearman $\rho$ compares origin FE before and after content controls. ORs are main-panel origin $\times$ genre interactions.}
\label{tab:coprod_sensitivity}
\end{table}

\end{document}